\documentclass{elsarticle}
\usepackage{float}
\usepackage{graphicx} 
\usepackage{subcaption}
\usepackage{gensymb}
\usepackage{amsmath}
\usepackage{xcolor}
\usepackage{longtable}
\usepackage{booktabs}
\usepackage{hyperref}

\begin{document}
\begin{frontmatter}
\title{Closures for drag, lift, and torque for dynamic arrays of spherocylinders using an Immersed Boundary Method}
\author[1,2]{R. Panjabi}
\author[1,2]{A.H. Huijgen}
\author[1,2]{M.W. Baltussen\corref{cor1}}
\address[1]{Department of Chemical Engineering and Chemistry, Multiphase Flows for Energy Applications, Eindhoven University
of Technology, P.O. Box 513, 5600 MB Eindhoven, The Netherlands \fnref{1}}
\address[2]{Eindhoven Institute for Renewable Energy Systems, Eindhoven University of Technology, Eindhoven, The Netherlands, P.O. Box 513, 5600 MB Eindhoven, The Netherlands 
\fnref{2}}

\ead{m.w.baltussen@tue.nl}
\cortext[cor1]{Corresponding author}

\begin{abstract}
Non-spherical particles are frequently encountered in industrial particle-processing applications, including granulation, conveying, and fluidization. 
Understanding the hydrodynamic forces acting on these particles is essential for optimizing these processes. 
Although previous studies have derived hydrodynamic correlations from static configurations, this work presents the first particle-resolved computational fluid dynamics simulations to determine the drag force and hydrodynamic torque of freely moving spherocylinders with an aspect ratio of 4. The suspensions have solid fractions of $\phi = {0.1-0.4}$ and Reynolds numbers of $Re = 5-500$.
Independent of initial configuration, the particles adopt a random orientation distribution with a slight preferred orientation of ~60$\degree$ relative to the flow direction.
The drag force scales with the sine-squared of the orientation angle, whereas the lift and pitching torque scale with a combination of the sine and cosine of the orientation angle.
Drag force, lift and pitching torque all increase with increasing Reynolds number and solid fraction, while the lateral drag and other torque components are not significant. 
As the random particle motion introduces substantial variability in these quantities, the mean and standard deviation of the significant forces and torque are correlated across the investigated flow conditions.
Besides these correlations, the moving particle simulations also provide an integral timescale for the fluctuations. 
All these correlations combined model the full dynamics of moving particles using a stochastic model to describe the full dynamics of processes such as fluidization.
\end{abstract}
\end{frontmatter}
\section{Introduction}
Gas-solid fluidized beds are widely employed in the chemical, food, energy, and pharmaceutical industries.
In such systems, particles attain a fluid-like state when the upward forces exerted by the gas balance the gravitational force acting on them, a process known as fluidization. 
They are characterized by intense mixing, resulting in enhanced heat and mass transfer rates compared to other reactor designs. 
Because dense fluidized beds are optically inaccessible, experimental data on fully three-dimensional systems remain scarce, which motivates the need for reliable numerical models \cite{Alobaid2022ProgressEngineering, Mema2020FluidizationTracking}. 
Computational Fluid Dynamics (CFD) allows for the analysis of complex fluid structures and the influence of various parameters on fluidization.
In fluidized beds, multiple interacting length scales are involved, ranging from the particle level to macroscopic bed behavior, requiring a multiscale approach. 
Mesoscale and Macroscale models, such as Euler-Lagrange and Euler-Euler approaches, describe bed behavior based on particle-scale closure models that incorporate fluid–particle interactions, like the drag force, lift, and torque. 
Consequently, accurate closures are essential for macroscale simulations and for the effective design and operation of fluidized beds.\\

Many particles involved in these processes are non-spherical, such as wood pellets or pharmaceutical granules. 
One of the often occurring shapes is approximately a spherocylinder: a cylinder with hemispherical caps. 
The aspect ratio, defined as the ratio of the total particle length to its diameter, characterizes the elongation of the particle compared to a sphere.
Spherocylinders with an aspect ratio of 4 are commonly investigated in the literature \cite{Mahajan2018Non-sphericalStudy, Mema2020FluidizationTracking, Sanjeevi2020HydrodynamicEffects} and are therefore also considered in this work.
As the drag force on non-spherical particles differs substantially from that on volume-equivalent spheres \cite{Mema2020FluidizationTracking, Kleinstreuer2013LungAerosol, HILTON20101584}, it is crucial to accurately describe the hydrodynamic forces and torques of these particles.\\

This most widely used method represents these particles as volume-equivalent spheres, effectively neglecting the particle shape, orientation effects, lift and torque contribution. This leads to inaccuracies in predicting key quantities, including the minimum fluidization velocity, bed dynamics, and pressure drop \cite{Sanjeevi2018DragNumbers}. 
Another approach is to correct the drag correlation for an isolated spherocylinder with a voidage correction function originally developed for spherical particles, for example, that of \citet{DiFelice1994TheSystems}. 
For the drag on the isolated spherocylinders, the general non-spherical drag closure proposed by \citet{Holzer2008NewParticles} is widely employed in the literature \cite{Sanjeevi2020HydrodynamicEffects, Mema2021FluidizationscpCFDDEM/scp}. 
In this correlation, the particle orientation is accounted for indirectly through the streamwise and crosswise sphericity, which are defined from the projected area. For lift and torque, no closures are provided. 
Moreover, the voidage function was derived for spherical systems, which may not accurately represent non-spherical behavior \cite{Sanjeevi2020HydrodynamicEffects}. \\

To address these limitations, \citet{Sanjeevi2020HydrodynamicEffects} investigated the effects of particle orientation and voidage on the hydrodynamic behavior of static monodisperse arrays of spherocylinders with an aspect ratio of 4. 
Their results highlighted the strong influence of the particle orientation on the forces and torque, similar to an isolated spherocylinder. 
However, the force exhibited significantly larger variability in dense systems, especially at larger Reynolds numbers and for denser systems, as the particles encounter non-uniform flow conditions.
Additionally, they observed that the drag force, normalized by the equivalent Stokes drag, becomes independent of the Reynolds number in the viscous regime before transitioning to a linear dependence on Reynolds number at the inertial regime, similar to what has been observed for spheres.
Furthermore, it was found that the lift forces become increasingly significant with increasing Reynolds number, emphasizing its importance. From these results, multi-particle drag, lift, and torque closures were developed for spherocylinders as functions of Reynolds number (Re), solids fraction ($\phi$), and incident angle ($\theta$).\\

The applicability of the closures proposed by \citet{Sanjeevi2020HydrodynamicEffects} in fluidized bed simulations was subsequently explored by \citet{Mema2021FluidizationscpCFDDEM/scp}. 
They compared these closures with the conventional combination of the \citet{Holzer2008NewParticles} drag model with \citet{DiFelice1994TheSystems} voidage correction. 
Comparison with experiments revealed that the multi-particle closures provide an improved prediction of the average particle orientation and spatial distribution of particles within the bed. To extend these correlations to other aspect ratios, \citet{Huijgen2026AMethod} have performed simulations on static random arrays of spherocylinders with varying lengths and derived drag and lift correlations based on the results. These show these quantities are very dependent on the length of the particles.
However, all of these closures were derived from static arrays, so the effect of particle mobility on the hydrodynamic forces was not taken into account.\\

Similar efforts have been undertaken to develop force closures for other static arrays of non-spherical particle shapes such as ellipsoids. 
\citet{Li2023DirectEllipsoids} investigated the flow through static arrays of prolate and oblate ellipsoids with varying aspect ratios at moderate Reynolds numbers (up to Re = 100). 
The mean drag force strongly depends on particle alignment and is attributed to changes in projected area and the differing flow pathways through the array.
This is consistent with the strong dependence of the hydrodynamic forces on the incident angle observed for spherocylinders.
Furthermore, the lift forces increase significantly with increasing Reynolds numbers, exhibiting larger variations than the drag, similar to spherocylinders. 
Based on these findings, drag and lift correlations are proposed as function of Reynolds number (Re), solids fraction ($\phi$), incident angle ($\theta$), aspect ratio ($\beta$), and the Hermans orientation factor (S), which denotes the average particle orientation.\\

Although these multi-particle closures represent a significant improvement over conventional approaches, \citet{Tang2016DirectSuspensions} demonstrated for spherical particles that mobility and collisions can substantially alter the drag force with respect to the correlations derived from static arrays. 
For non-spherical particles, additional effects such as particle rotation and preferential orientation in the bed can further modify the surrounding flow field, thereby influencing both hydrodynamic forces and torques. 
Thus, for fluidized bed applications, hydrodynamic closures should be developed from configurations of freely moving spherocylinders rather than from fixed arrays. 
In this work Direct Numerical Simulations (DNS) of dynamic monodisperse freely moving arrays of spherocylinders particles with an aspect ratio of 4 are performed using the Immersed Boundary Method (IBM). On the basis of these simulations, closures for the hydrodynamic forces and torque are derived.

\section{Methodology}
DNS simulations are performed for the fluid-particle suspension in a fully periodic domain. The fluid is assumed to be Newtonian, incompressible, and isothermal. A structured staggered Cartesian grid is considered where the conservation of mass and momentum of the fluid is given by Equations \ref{eq:continuity} and \ref{eq:Momentume_conserve}, respectively.
\begin{align}
    \nabla \cdot \mathbf{u} & =0 \label{eq:continuity} \\
    \rho \left[\frac{\partial \mathbf{u}}{\partial t} + \nabla \cdot(\mathbf{u} \mathbf{u})\right]& =-\nabla p - \nabla \cdot\tau+\rho \mathbf{a} \label{eq:Momentume_conserve}
\end{align}
Here, $\mathbf{u}$ is the velocity of the fluid, $p$ is the pressure, $\tau$ is the viscous stress ( $\tau =-\mu \left[\nabla \mathbf{u} + (\nabla \mathbf{u})^{T}\right]$, where $\mu$ is the dynamic viscosity), $\rho$ is the density and $\mathbf{a}$ is the net acceleration of the fluid due to an external body force. The flow is driven by a uniform body force, similar to the methodologies of \citet{Tang2016DirectSuspensions} and \citet{Sanjeevi2020HydrodynamicEffects}. Subsequently, the pressure field does not include the hydrostatic pressure or an imposed pressure gradient. 
\\

 The fluid equations are solved using a two-step projection-correction method. During the projection step, a tentative velocity field $\mathbf{u^*}$ is computed from Equation \ref{eq:Momentume_conserve} using the previous pressure field. The convective term is discretized using a MINMOD flux limiter \cite{Roe1986Characteristic-BasedEquations} based on a differed correction implementation. The viscous stress term is discretized with a central differencing scheme which is solved semi-implicitly according to the implementation of \citet{Dijkhuizen2010DNSDevelopment}. The implicit contributions are solved using the Biconjugate gradient stabilized method (BiCGSTAB2) \cite{vanderVorst1992Bi-CGSTAB:Systems}, with the Chebyshev preconditioner from the Ifpack2 package of the Trilinos project \cite{Mayr2026Trilinos:Scale}. To satisfy continuity, the pressure correction ($\delta p$) is solved and the tentative velocity field is updated as shown in Equations \ref{eq:pressure_correct} and \ref{eq:vel_correct}, respectively.
\begin{align}
&\nabla \cdot\left[\frac{\Delta t}{\rho} \nabla(\delta p)\right]=\nabla \cdot \mathbf{u}^* \label{eq:pressure_correct}\\
&\mathbf{u}^{n+1}=\mathbf{u}^*-\frac{\Delta t}{\rho} \nabla \delta p \label{eq:vel_correct}
\end{align}
$\delta p$ is also solved via the BiCGSTAB2 method utilizing the Algebraic MultiGrid preconditioner from the Trilinos MueLu package \cite{Mayr2026Trilinos:Scale}. The updated pressure field is anchored by prescribing a reference pressure at a single location. For the reference pressure, 0 Pa is chosen due to the high floating point density around zero.
\\

To reach a target Reynolds number, the initial body force is estimated using the drag closure for static spherocylinder assemblies as proposed by \citet{Sanjeevi2020HydrodynamicEffects}. As the mean Reynolds number generally deviates from the target during the simulation, the flow controller introduced by \citet{Sanjeevi2020HydrodynamicEffects} is used which continuously adjusts the body force to keep the Reynolds number close to the target, until quasi steady-state is reached. 
\\

The no-slip boundary condition is enforced on the surface of the spherocylinders using a second-order implicit ghost-cell IBM of \citet{Deen2012DirectSystems}. In this method, the discretized momentum equations are modified for the fluid nodes adjacent to the surface, which removes the dependence of the fluid velocity nodes to the velocity nodes inside the particle by directional extrapolation of the fluid nodes and the surface velocity to the solid velocity node. For a detailed explanation of the method, the interested reader is referred to the work of \citet{Deen2012DirectSystems}.
\\

The six degrees of freedom of the particles are described by the Newton's equation of motion:
\begin{align}
& m_p \frac{d \mathbf{u}_p}{d t}=-\oint_{\Gamma_p}(\mathbf{\tau} \cdot \mathbf{n}+p \mathbf{n}) d S+m_p \mathbf{g} \label{eq:Vel_up} \\
& \mathbf{I}_p \frac{d \mathbf{\omega}_p}{d t} + \mathbf{\omega}_p \times (\mathbf{I}_p \mathbf{\omega}_p)=-\oint_{\Gamma_p}\left(\mathbf{r}_{\Gamma_p}-\mathbf{r}_p\right) \times(\mathbf{\tau} \cdot \mathbf{n} + p\mathbf{n}) d S \label{eq:angular_vel_up}
\end{align}
where $m_p$ and $\mathbf{I}_p$ denote the particle mass and inertia tensor, respectively. $\mathbf{u}_p$, $\mathbf{\omega}_p$, $\mathbf{r}_p$ are the translational velocity, rotational velocity and position vector, respectively. $(\boldsymbol{\tau} \cdot \mathbf{n})$ and $p\,\mathbf{n}$ represent the viscous and pressure (form) drag forces, $\mathbf{g}$ is the gravitational acceleration, and $\Gamma_p$ denotes the particle surface. To perform the time integration of Equations \ref{eq:Vel_up} and \ref{eq:angular_vel_up}, a forward Euler time discretization scheme is used.
\\

The viscous force is calculated based on the velocity gradients obtained from the second-order IBM stencil. The projected area is taken as the cell face area, corrected for the transpose terms using the area correction method from \citet{Baltussen2015BubblesFlows}. The form drag is obtained via a linear extrapolation of the pressure at the surrounding fluid nodes to the object's surface \cite{ Baltussen2015BubblesFlows, Deen2012DirectSystems}.
\\

Note that the velocity update formulation for spheres given by Deen et al. \cite{Deen2012DirectSystems} is extended to account for non-spherical particles by accounting for the form torque, torque from the pressure field of the surrounding fluid, and the gyroscopic torque ($\mathbf{\omega}_p \times (\mathbf{I}_p \mathbf{\omega}_p)$). For spheres, the form torque is negligible due to the symmetry of the pressure field, while for non-spherical particles the deviation of the center of pressure from the geometric center generates a torque \cite{Castang2021PressureRange}. The gyroscopic torque originates from the time varying inertia tensor of the particles resulting in the characteristic wobbling motion of elongated bodies \cite{Goldstein2002ClassicalMechanics}. 
\\
\subsection{Non-spherical particle collision}
Collisions are processed sequentially using the event-driven algorithm of \citet{Hoomans1996DiscreteApproach}. This algorithm requires determining the time of impact between the particles. A two-phase collision detection is used that reduces computation costs by filtering particles that can collide within a time step in the first phase \cite{Mirtich1997EfficientDetection}. In this broad phase, potentially colliding objects are filtered by checking for overlap of their bounding spheres. Only these overlapping pairs are considered in the second phase, the narrow phase, which computes the time of impact. For non-overlapping pairs, the time of impact is given by the time it takes for the bounding spheres to intersect \cite{Allen1990ComputerLiquids}, ensuring that no collisions are missed. The narrow phase starts with a check for overlap over the particles as at the intersection of their bounding spheres, there might be direct impact of the particles whose collisions are resolved immediately. This occurs mainly for particles approaching with the tips of their hemispherical caps. Otherwise, iterative root-finding algorithms are used to estimate the time of impact. In this work, two approaches are considered: Bisection and Conservative Advancement (CA), both of which are already widely used for collision detection in fields such as robotics, game development, and physics engines \cite{BuddinghAccurateDetection,Catto2013Continuousbox2d,Mirtich1989Impulse-basedSystems}.
\\

The Bisection method uses a two-sided root-finding bisection method to determine the time of impact. Pairs are considered colliding when the particles overlap when extrapolated to the end of the time step. Using a bisection root finding method, the impact time can be determined with the desired accuracy. While the method is simple to implement and has low computation cost, it might miss a collision if the timestep is too large \cite{BuddinghAccurateDetection, Catto2013Continuousbox2d}.
Conservative advancement (CA), developed by \citet{Mirtich1989Impulse-basedSystems}, is a one-sided root-finding algorithm that iteratively computes a safe time step to move particles. Progressively, the trajectory of the spherocylinders is extrapolated using this time step until overlap occurs within a specified tolerance \cite{Mirtich1989Impulse-basedSystems}. By its design, this method will not miss collisions but it is computationally expensive compared to the Bisection method. 
In DNS simulations, the time steps are sufficiently small to ensure that the risks of missing collisions using the Bisection method are negligible. Therefore, the Bisection method is integrated into the event-driven algorithm due to it's lower computation cost.
\\

To determine the overlap between non-spherical particles, the minimum distance between the central line segment (i.e. the line segment connecting the two hemispherical caps of the spherocylinders) of two interacting spherocylinders should be less than or equal to the sum of the radii. A small numerical tolerance is added to this criterion to prevent inter-penetration of particles. This minimum distance between the line segments can be derived by minimizing the distance between two arbitrary points on these segments, yielding: 
\begin{align}
    &\mathbf{D}(\lambda_{i, \mathrm{min}}, \lambda_{j, \mathrm{min}}) = \mathbf{P}_{i} - \mathbf{P}_{j} + \lambda_{i, \mathrm{min}} \mathbf{d}_i - \lambda_{j, \mathrm{min}} \mathbf{d}_j, \label{eq:min_dist} \\
    &\lambda_{i, \mathrm{min}} = \frac{(\mathbf{P}_{ij} \cdot \mathbf{d}_j)(\mathbf{d}_i \cdot \mathbf{d}_j) - (\mathbf{P}_{ij} \cdot \mathbf{d}_i)\mathbf{d}_j^2}{\mathbf{d}_i^2\mathbf{d}_j^2 - (\mathbf{d}_i \cdot \mathbf{d}_j)^2}, \\
    &\lambda_{j, \mathrm{min}} = \frac{(-\mathbf{P}_{ij} \cdot \mathbf{d}_i)(\mathbf{d}_i \cdot \mathbf{d}_j) + (\mathbf{P}_{ij} \cdot \mathbf{d}_j)\mathbf{d}_i^2}{\mathbf{d}_i^2\mathbf{d}_j^2 - (\mathbf{d}_i \cdot \mathbf{d}_j)^2},
\end{align}
where, $\mathbf{D}$ is the minimum distance vector between the line segments of the pair. $\mathbf{P}_{i}$ and $\mathbf{P}_{j}$ are one of the end-points of the central line segments with $\mathbf{P}_{ij} = \mathbf{P}_i - \mathbf{P}_j$. $\mathbf{d}_i$ and $\mathbf{d}_j$ are the orientation vectors of the pair, and $\lambda_{i, \mathrm{min}}$ and $\lambda_{j, \mathrm{min}}$ are the scalar parameters of the segments where the minimum distance occurs.
\\

When the segments are parallel, the minimum distance is degenerate (infinitely many solutions along the line segments). For this case, the minimum distance vector (Equation \ref{eq:min_dist}) is evaluated at the centers of the segment ($\lambda_{i, min} = \lambda_{j, min} = 0.5$). If $\lambda_{i, \mathrm{min}}$ or $\lambda_{j, \mathrm{min}}$ are outside the interval [0, 1], the minimum distance vector occurs at one of the end-points, which is found by taking the minimum of the four possible end-point solutions.
\\

To resolve the detected collisions, momentum is exchanged in the collision normal direction, using a frictionless impulese based method. The magnitude of the normal impulse is derived based on the conservation of linear and angular momentum \cite{NewcastleUniversity2017PhysicsResponse} given by: 
\begin{align}
    J = \frac{-(1 + \varepsilon_n)\mathbf{v_{p, ij}} \cdot \mathbf{n_{p, ij}}}{\frac{\mathbf{n_{p,ij}} \cdot \mathbf{n_{p,ij}}}{m_{p,i}} + \frac{\mathbf{n_{p,ij}} \cdot \mathbf{n_{p,ij}}}{m_{p, j}} + \left(\mathbf{I_{p, i}}^{-1} (\mathbf{r_{C,i}} \times \mathbf{n_{p,ij}}) \times \mathbf{r_{C,i}}  + \mathbf{I_{p, j}}^{-1} (\mathbf{r_{C,j}} \times \mathbf{n_{p, ij}}) \times \mathbf{r_{C,j}}\right) \cdot \mathbf{n_{p,ij}}}
\end{align}
Here, the subscripts i and j denote the two colliding spherocylinders. The parameter $\varepsilon_n$, which is set to unity, is the normal restitution coefficient, $\mathbf{r_{C}}$ is the vector from the center of mass to the point of collision on the spherocylinder, $\mathbf{n_{p,ij}}$ is the unit collision normal. $\mathbf{v_{p, ij}}$ is the relative velocity of the colliding pair, given by:
\begin{align}
    \mathbf{v_{p, ij}}= \mathbf{u_{p, i}}+ \mathbf{\omega_{p,i}} \times \mathbf{r_{C,i}} - \mathbf{u_{p, j}} - \mathbf{\omega_{p,j}} \times \mathbf{r_{C,j}}
\end{align}

Using the calculated impulse magnitude, the updated translational and rotational velocities are determined by: 
\begin{align}
    &\mathbf{u'_{p, i}} = \mathbf{u_{p, i}} + \frac{J \mathbf{n_{p,ij}}}{m_{p, i}} \label{eq: momen} \\
    &\mathbf{\omega_{p,i}'} \times \mathbf{r_{C,i}} = \mathbf{\omega_{p,i}} \times \mathbf{r_{C,i}} + \mathbf{I_{p, i}}^{-1} (\mathbf{r_{C,i}} \times J \mathbf{n_{p, ij}}) \times \mathbf{r_{C,i}} \label{eq: angular_momem}
\end{align}

To prevent any numerical problems, the residual overlap between the spherocylinders is removed after the momentum exchange. In addition, the numerical tolerance in the collision detection may occasionally identify overlapping particles as colliding while separating, also for these particles the overlap is removed before advancing.
\\
\subsection{Force representation}
To ensure consistency, the definitions of the forces used in  the results are clarified below. When exposed to a flow field, particles in a assembly  primarily experience two forces: the force $\mathbf{F}$ exerted by the surrounding flow field and the buoyancy force  $\mathbf{F_b}$ due to the pressure gradient. The sum of these forces is the total hydrodynamic force on the particles $\mathbf{F}_{f\rightarrow p}$. Literature reports both $\mathbf{F}$ and $\mathbf{F}_{f\rightarrow p}$ as the drag force \cite{Tang2016DirectSuspensions}. In this work, $\mathbf{F}$ will be reported as the drag force. For simulations requiring the total hydrodynamic force, $\mathbf{F}_{f\rightarrow p}$ can be obtained by dividing the reported force $\mathbf{F}$ by the void fraction as demonstrated by \citet{Tang2016DirectSuspensions}. The reported forces and torques are further normalized with respect to their isolated Stokes equivalent similar to the work of \citet{Sanjeevi2020HydrodynamicEffects} :
\begin{align}
    [F_D, F_L, F_P] = \frac{\mathbf{F}}{3\pi\mu d_{eq}|\mathbf{u_s}|} \\
    [T_D, T_L, T_P] = \frac{\mathbf{T}}{2 \pi \mu d_{eq}^2 |\mathbf{u_s}|}
\end{align}
where $d_{eq}$ is the volume equivalent diameter and $\mathbf{u_s}$ is the superficial slip velocity. The superficial slip velocity is defined as
\begin{equation}
\mathbf{u_s} = (1-\phi)\left[\langle\mathbf{u}\rangle - \langle\mathbf{u_p}\rangle\right],
\end{equation}
where $\phi$ is the solid fraction. Consequently, the definition of the Reynolds number (Re) in this work is $\rho |\mathbf{u_s}| d_{eq} / \mu$.
\\

\begin{figure}
    \centering
    \includegraphics[width=0.5\linewidth]{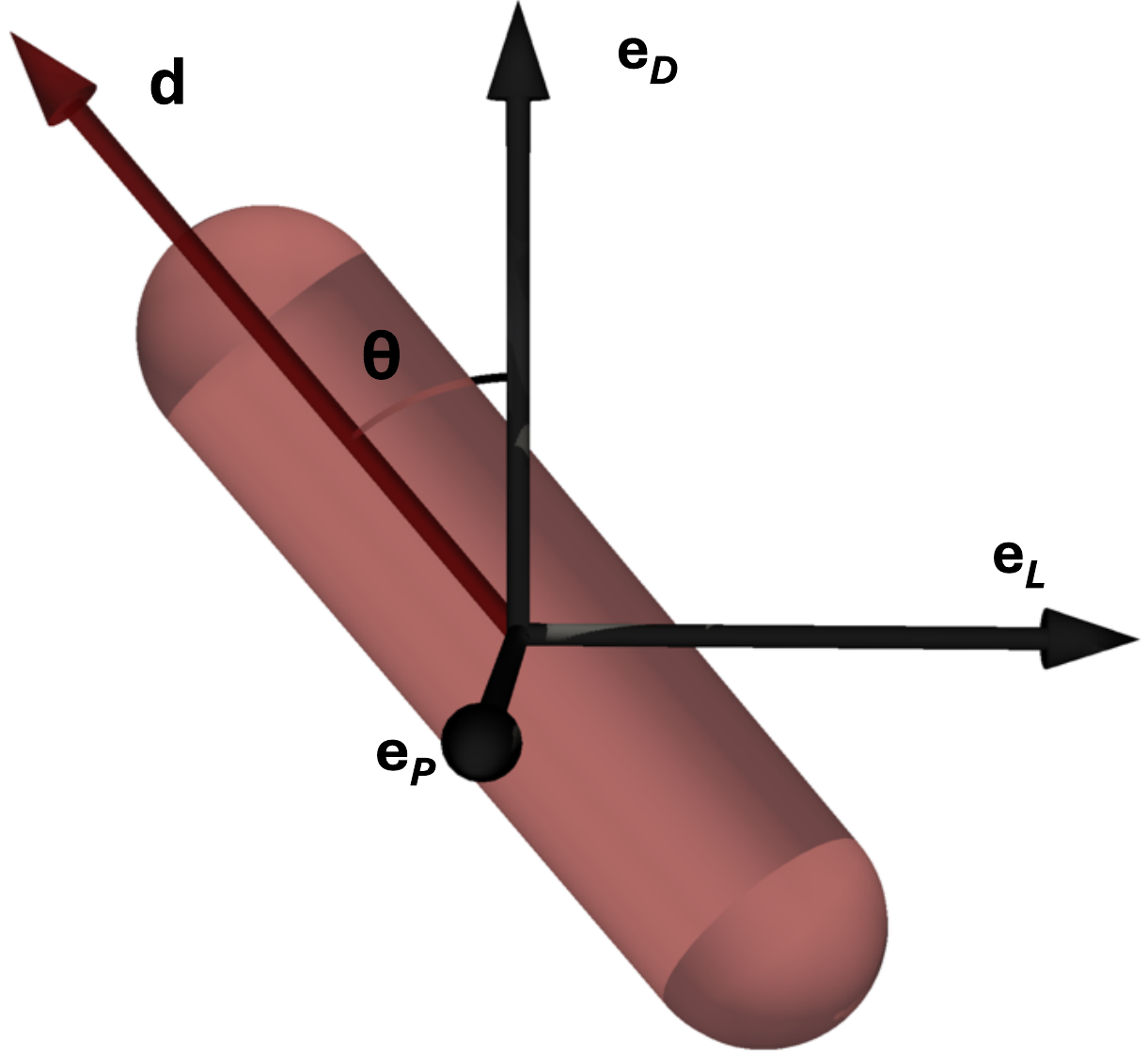}
    \caption{Local reference frame of a spherocylinder. $\mathbf{e_D}$, $\mathbf{e_L}$ and $\mathbf{d}$ lie in the same plane, while $\mathbf{e_P}$ is perpendicular to this plane.}
    \label{fig:local_particle}
\end{figure}

Due to the non-spherical shape, the orientation of the particle influences the hydrodynamic quantities. Therefore, we adopt the local reference frame of \citet{Sanjeevi2020HydrodynamicEffects}, as shown in Figure \ref{fig:local_particle}. The force and torque experienced by the particles are decomposed along three unit vectors $\mathbf{e_D}$, $\mathbf{e_L}$ and $\mathbf{e_P}$. The vector $\mathbf{e_D}$ denotes the direction of the drag force $F_D$ and is parallel to the superficial slip velocity of the particle. The vector $\mathbf{e_L}$ denotes the direction of the lift force $F_L$, which is perpendicular to $F_D$ and lies in the plane defined by the orientation axis and $F_D$. Finally, $\mathbf{e_P}$ denotes the axis of the pitching torque $T_P$. For use in Euler-Lagrange simulations, the orientation-dependent hydrodynamic quantities will be reported in this local reference frame. In contrast, the ensemble-averaged forces will be reported in the global reference frame for use in Euler-Euler simulations.

To study the relative orientation of the particles, the probability density function (PDF) of the cosine of the angle ($\theta$) between the particle orientation vector and $\mathbf{e_D}$ is evaluated. The use of cosine of the angle, rather than of the angle, avoids the geometric bias present in the polar angle space, effectively preventing under-representation of the flow-aligned orientation\cite{Sanjeevi2020HydrodynamicEffects}.
\\

In addition to the PDF, the orientation is quantified using the Herman's orientation factor, which is widely used in polymer science \cite{Hermans1946QuantitativeDiagram}. In the present work, this quantity is used to characterize both the mutual alignment of the particle assembly and the alignment of the particles relative to the flow direction. The Herman's orientation factor ($S$) is defined as:
\begin{equation}
    S  = 0.5\left(3\overline{cos^2\gamma}-1\right)
\end{equation}
where $\gamma$ is the angle between the particle orientation vector ($\mathbf{d}$) and the chosen reference direction. Note that $S$ ranges from $-0.5$ to $1$, where $S = -0.5$ means  perpendicular to the reference direction, $S = 1$ alignment with the reference direction, and $S = 0$ indicates a random (isotropic) orientation relative to the reference direction \cite{Hermans1946QuantitativeDiagram}.

\section{Validation and Verification}
\citet{Huijgen2026WetApproach} have already performed  verification and validation for fluid-solid interactions on a single sphere. Therefore, the verification and validation in this work focus on the  fluid-solid interactions under fully periodic boundary conditions, for dynamic arrays of spheres and for an isolated, static spherocylinder.

\subsection{Simple cubic array of spheres}
\begin{figure}
    \centering
    \includegraphics[width=0.6\linewidth]{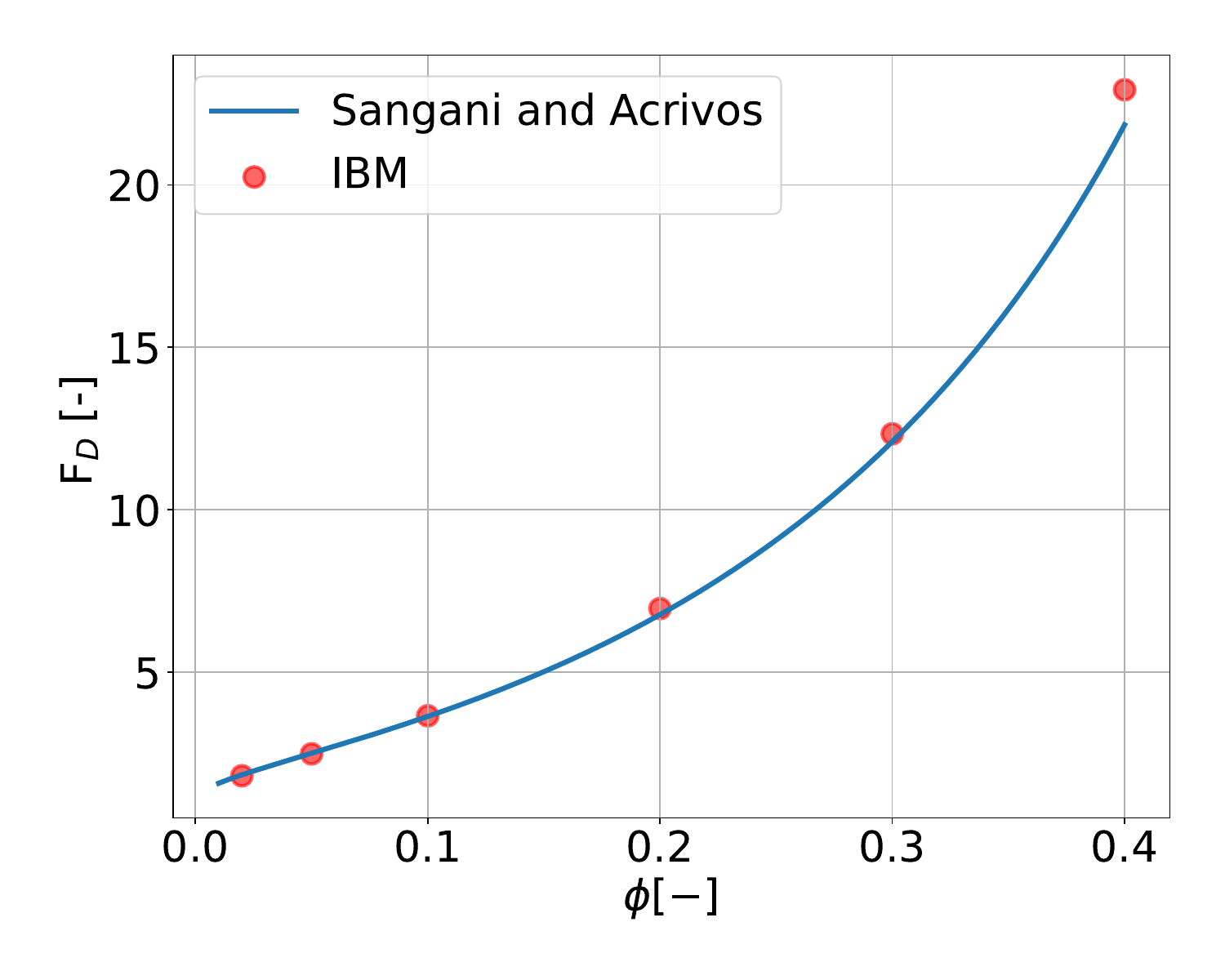}
    \caption{Drag force for an SC array of spheres compared to the analytical solution given by Sangani and Acrivos \cite{Sangani1982SlowSpheres}.}
    \label{fig:Sangani}
\end{figure}

To validate the implementation of periodic boundary conditions, the Stokes flow is simulated through a simple cubic (SC) array of spheres by placing a single spherical particle in a fully periodic domain with a grid resolution of 15 $d / \Delta x$ at a Re of 0.1. The solid fraction is varied by varying the domain size with a fixed the diameter of the particles. Figure \ref{fig:Sangani} shows an increase in the drag force with an increasing solid fraction, which can be explained by the decrease in available void space and thus an increase in the velocity gradients and the resulting drag force \cite{Sangani1982SlowSpheres}. There is a significant deviation from the prediction at solid fraction of 0.4, which is caused by the domain size becoming comparable to the particle diameter resulting in an overestimation of the drag force. 
\subsection{Dynamic array of spheres} \label{sec:sphere_verification}
\begin{figure}
    \centering
    \includegraphics[width=1\linewidth]{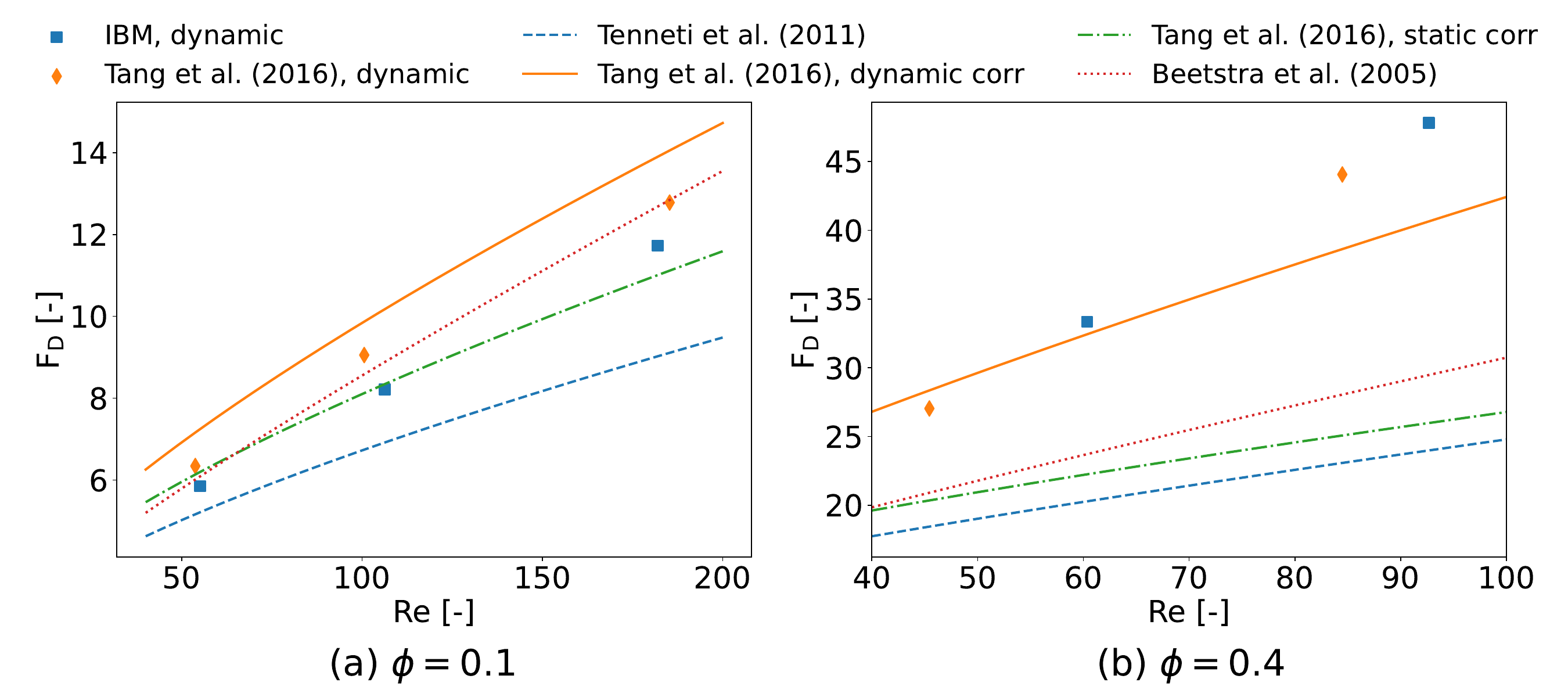}
    \caption{Drag force of dynamic arrays of spheres compared to results of dynamic and static arrays from literature \cite{Tang2016DirectSuspensions, Tenneti2011DragSpheres, BeetstraDragSpheres}.}
    \label{fig:sphere_verification}
\end{figure}

To validate the dynamic arrays of particles, a simulation is performed with identical to the settings used by \citet{Tang2016DirectSuspensions}. The random packings of spheres are generated using PACKMOL \cite{Martinez2009PACKMOL:Simulations}, and the used solid fractions are 0.1 and 0.4. Figure \ref{fig:sphere_verification} shows the comparison of these results from literature \cite{Tang2016DirectSuspensions,Tenneti2011DragSpheres, BeetstraDragSpheres}. At a solid fraction of 0.1, the drag force obtained in this work is similar to both the  correlations and results of \citet{Tang2016DirectSuspensions}. However, at high solids fractions the static correlations are not able to predict the increase in the drag force, which is shown in both the current results and the results of \citet{Tang2016DirectSuspensions} emphasizing the importance of dynamics of the particles. The small differences with the results of \citet{Tang2016DirectSuspensions} are attributed to the difference in the IBM methodology used. 

\subsection{Isolated spherocylinder}
Additionally, the representation of the spherocylinder is validated with flow past an isolated spherocylinder with an aspect ratio of 4 at Re = 100. The domain size was based on \citet{Sanjeevi2018DragNumbers} and the simulation settings are given in Table \ref{tab:properties_spherocylinder_isolated}. As the orientation of the particle influences the fluid-particle interactions, simulations are performed for different incident angles ranging from 0$\degree$ to 90$\degree$ and the results are compared with the correlations of \citet{Sanjeevi2018DragNumbers} and \citet{Feng2023ASpherocylinders}.
\begin{table}[]
    \centering
    \caption{Simulation settings for an isolated spherocylinder. Upstream, downstream and clearance lengths are taken from \citet{Sanjeevi2018DragNumbers}. Upstream and downstream lengths are defined relative to the particle's center, while the clearance length denotes the minimum distance between the surface of the particle and lateral walls.}
    \begin{tabular}{lll}
    \toprule
         Property & Value & unit \\
         \midrule
         Aspect ratio & $4$ & - \\
         CFL & 0.2 & - \\
         Re & 100 & - \\
         Resolution & 10 & $d_{eq} / \Delta x$ \\
         Upstream length & 5 & $d_{eq}$ \\
         Downstream length & 10 & $d_{eq}$ \\
         Clearance length & 7 & $d_{eq}$ \\
         \bottomrule
    \end{tabular}
    \label{tab:properties_spherocylinder_isolated}
\end{table}

\begin{figure}
    \centering
    \includegraphics[width=0.65\linewidth]{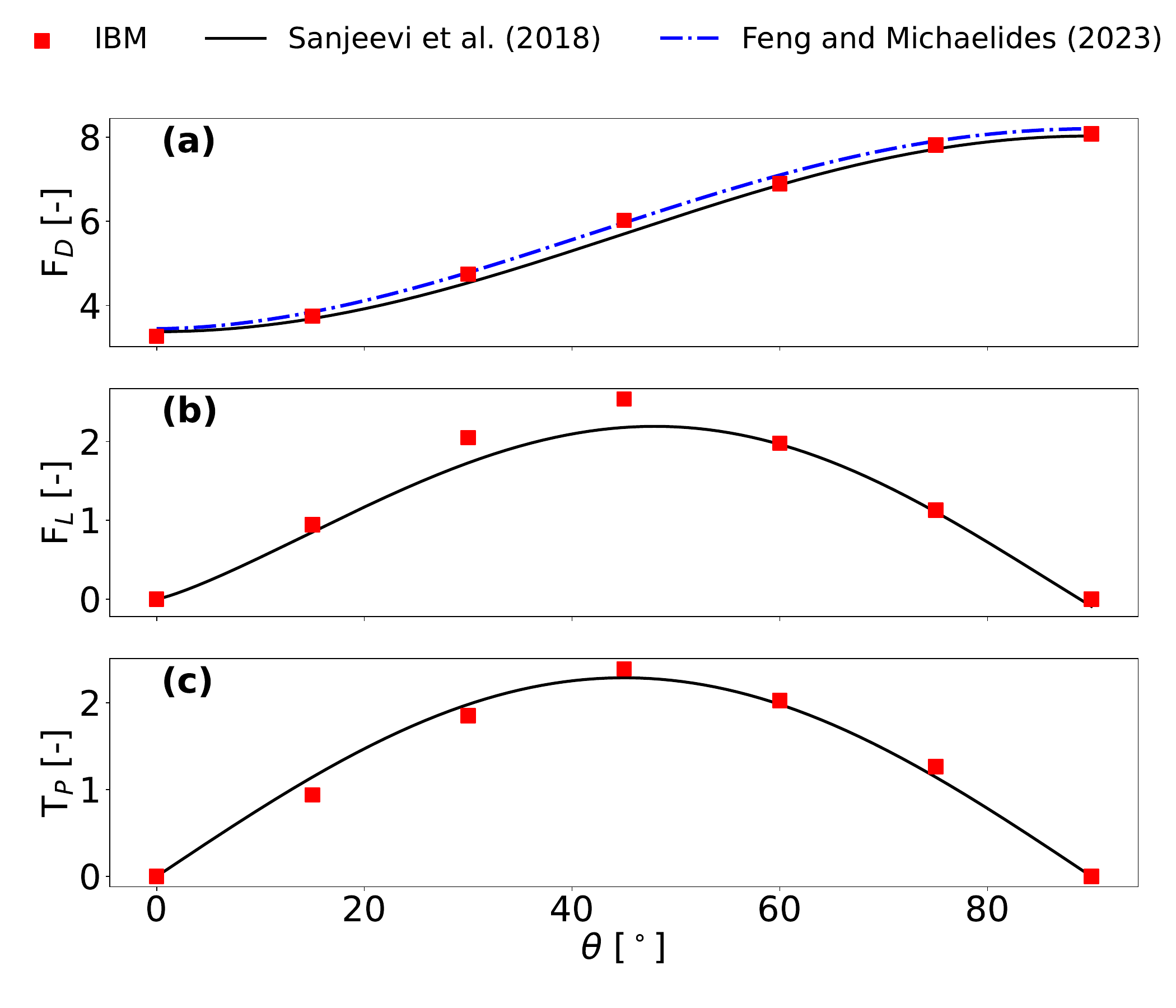}
    \caption{Orientation dependence of (a) drag force, (b) lift force and (c) pitching torque for an isolated spherocylinder compared to the correlations of \citet{Sanjeevi2018DragNumbers}, and \citet{Feng2023ASpherocylinders}.}
    \label{fig:isolated_spherocylinder}
\end{figure}

Figure \ref{fig:isolated_spherocylinder} shows good agreement between the results and these correlations for the orientation dependence of drag force, lift force, and pitching torque. The drag force increases with increasing incident angle and follows a sine-squared scaling, consistent with \citet{Sanjeevi2018DragNumbers} and \citet{Feng2023ASpherocylinders}. In addition to the drag force, the geometry of the spherocylinder generates a lift force. The lift force exhibits a peak around $\theta=45 \degree $, where the combination of projected area and geometric asymmetry is the strongest, while lift force is negligible at $\theta=0\degree$ and  $\theta = 90\degree$ due to symmetry. The pitching torque exhibits a similar angular dependence to the lift force due to the interplay between the pressure forces and the lever arm which increase and decrease with increasing incident angle,  respectively \cite{Castang2021PressureRange, Sanjeevi2017OnSpheroids}. 
\\

 The drag force, lift force and pitching torque show deviations of 2.5\%, 9.8\% and 8.4\%, respectively, compared to the correlations of \citet{Sanjeevi2018DragNumbers}. The lift force and pitching torque deviations exclude the values at $\theta=0\degree$ and  $\theta = 90\degree$ as the relative error is undefined for these cases. These deviations are likely due to the differences in the numerical methodology and grid resolution, as \citet{Sanjeevi2018DragNumbers} used a Lattice-Boltzmann approach at a resolution of 20 $d_{eq} / \Delta x$, whereas this section employs IBM at a resolution of 10 $d_{eq} / \Delta x$.

\section{Simulation setup}

In this study, particles with an aspect ratio of 4 and a density of 1200 kg m$^{-3}$ are considered, which is close to the physical properties of wood pellets \cite{Agu2019BehaviourChips}. 
The simulation settings are summarized in Table \ref{tab:properties_spherocylinders}.
Note that the initialized body force corresponds to a desired Reynolds number (Re$_\mathrm{target}$), while the actual Reynolds number obtained from the simulations could deviate from it. 
\\

\begin{table}[!htbp]
    \centering
    \caption{Simulation settings for a dynamic suspension of spherocylinders}
    \begin{tabular}{lll}
    \toprule
         Property & Value & unit \\
         \midrule
         Target Reynolds, Re$_\mathrm{target}$ &5, 50, 100, 300, 500&-\\
         Particle volume fraction, $\phi$ & 0.1, 0.2, 0.3, 0.4 &-\\
         Particle diameter, $d_p$ & $2.0 \times 10^{-3}$ & m \\
         Aspect ratio, $\beta$ & $4$ & - \\
         Particle density, $\rho_p$ & $1200$ & kg/m$^{3}$ \\
         Number of particles, N$_P$ & 100 & - \\
         Resolution, $d_{eq} / \Delta x$ & 15 & - \\
         Fluid density, $\rho$ & 1.293 & kg/m$^{3}$ \\
         Fluid viscosity, $\mu$ & $1.48 \times 10^{-5}$& Pa s \\
         CFL & 0.2 & - \\
         \bottomrule
    \end{tabular}
    \label{tab:properties_spherocylinders}
\end{table}

The initial spherocylinder packings are generated in Packmol \cite{Martinez2009PACKMOL:Simulations}, where an iterative algorithm is employed until an overlap-free configuration is achieved, resulting in randomized positions and orientations. Due to the non-uniformity of orientations in polar angle space, this procedure introduces a geometric bias where flow-aligned particles are under-represented \cite{Sanjeevi2020HydrodynamicEffects}. Although initial packing influences hydrodynamic quantities in static configurations \cite{Li2023DirectEllipsoids}, particles in dynamic systems are expected to evolve toward preferential orientation through tumbling, irrespective of their initial configuration. This hypothesis is validated in \ref{sec:particle_orientation}.
\\

\begin{figure}
    \centering
    \includegraphics[width=1.0\linewidth]{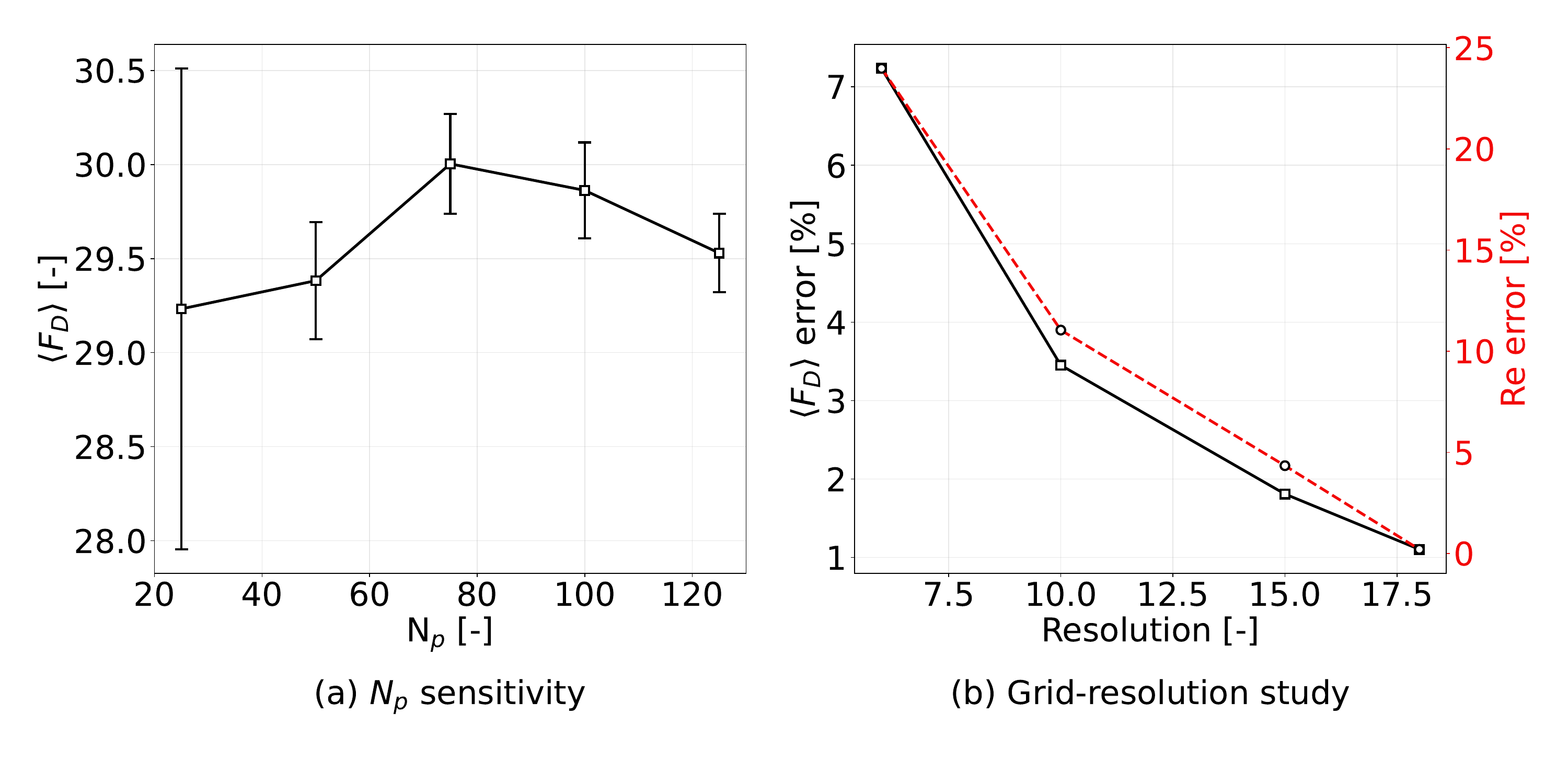}
    \caption{(a) Number of particles sensitivity using a resolution of 10 $d_{eq} / \Delta x$. (b) Grid-resolution study with 100 particles; $Re_\mathrm{target} = 100$ and $\phi = 0.3$ for both cases. Here, $\langle F_D\rangle$ is the domain averaged drag force.}
    \label{fig:domain_resolution_study}
\end{figure}

To determine a representative number of particles, simulations with varying number of particles are performed at Re$_\mathrm{target}$ = 100 and $\phi = 0.3$ using a resolution of 10 $d_{eq} / \Delta x$, with a constant body force. 
The average drag force in the domain ($\langle F_D\rangle$) is similar for each amount of particles, as indicated by Figure \ref{fig:domain_resolution_study}(a). Using 25 particles results in significant variability, in both Re and  $\langle F_D\rangle$, due to particles interacting with their own wakes in the small domain under fully-periodic boundary conditions \cite{Elmestikawy2025OnPR-DNS}. The variability decreases with increasing the number of particles, with the reduction becoming less pronounced beyond 75 particles. Therefore, 100 particles are selected for the remainder of the study. 
\\

Furthermore, the grid resolution is determined by performing simulations with 100 particles at Re$_\mathrm{target}$ = 100 and $\phi = 0.3$ using different resolutions. Figure \ref{fig:domain_resolution_study}(b) shows the decrease in error for both Re and $\langle F_D\rangle$. To balance accuracy and computational cost, a resolution of 15 $d_{eq} / \Delta x$ is selected for the remainder of the study. At this resolution, the $\langle F_D\rangle$ and Re deviate by approximately 2\% and 5\%, respectively, relative to the highest resolution.

\section{Results and discussion}

\subsection{Particle orientation} \label{sec:particle_orientation}
\begin{figure}
    \centering
    \includegraphics[width=1\linewidth]{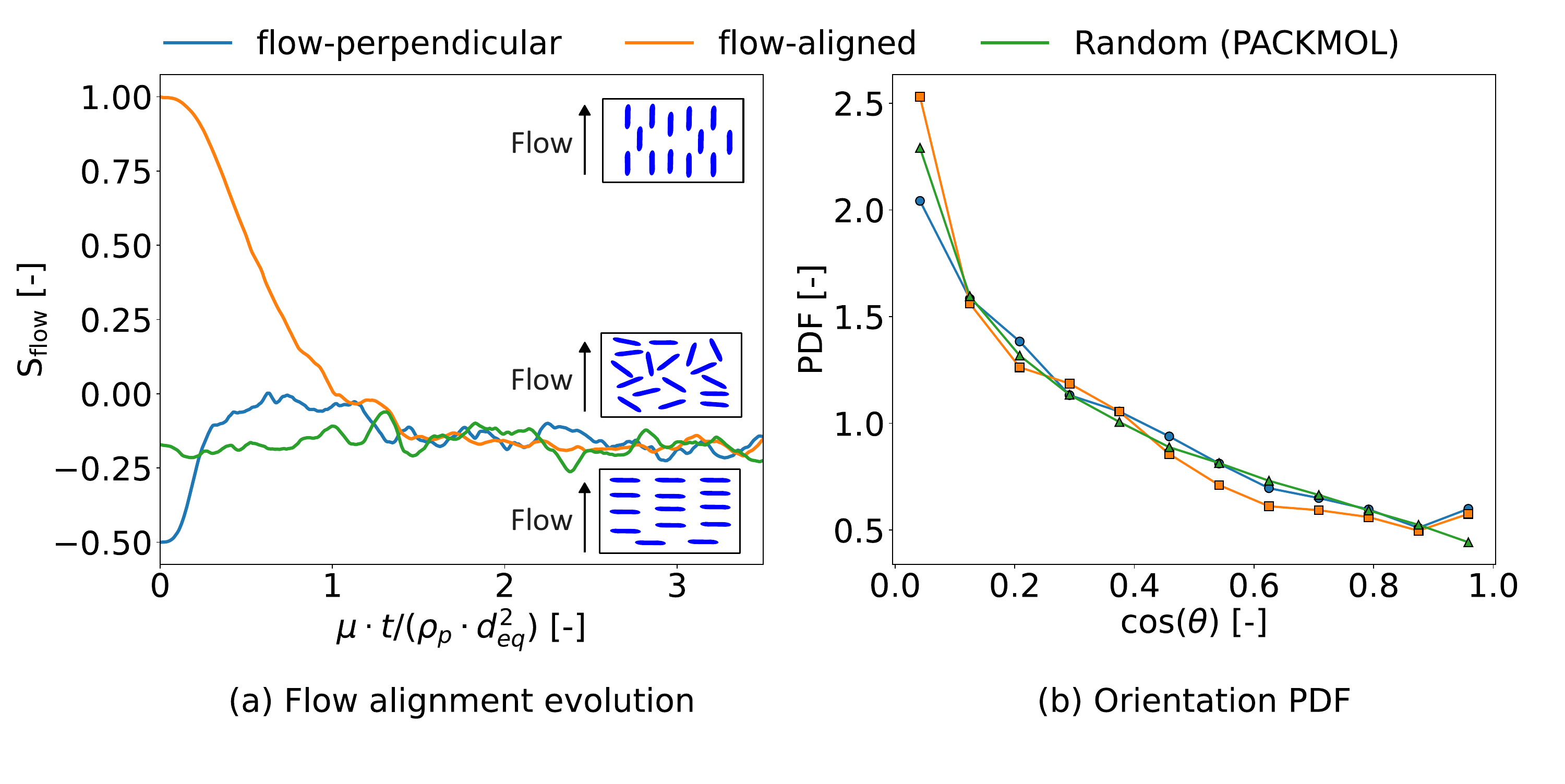}
    \caption{(a) Evolution of the particle-flow alignment, denoted by the Herman orientation factor ($S_\text{flow}$) and (b) Probability density function (PDF) of the particle orientation relative to flow direction. The influence of initial configuration is also demonstrated via 3 different initial packing.}
    \label{fig:particle_orientation}
\end{figure}

To investigate the preferential orientation of the particles, the Herman's orientation factor is tracked relative to the flow direction and mean orientation vector at Re$_\mathrm{target}$ = 100 and $\phi = 0.3$.  Figure \ref{fig:particle_orientation}(a) shows that all initial configurations evolve to similar states with $S_\text{flow}=[-0.2,0.1]$, indicating a mild preference for aligning perpendicularly to the flow direction. This is supported by the probability density function of the orientations relative to the flow direction in Figure \ref{fig:particle_orientation}(b). Furthermore, tracking the Herman's orientation relative to the mean orientation vector revealed that the particles orient randomly with respect to each other, irrespective of the initial configuration. This orientational behavior is observed across the parameter space, thus showing the independence of the initial configuration, Re, and $\phi$. The difference with the experimental results of \citet{Mema2020FluidizationTracking} can be explained by the large-scale velocity structures in the experimental fluidized bed, which are not considered in the unbounded particle configurations considered in this study.
\subsection{Forces and torques} \label{sec:forces_torques}
 Among the domain-average forces, only the domain-averaged drag force ($\langle F_D\rangle$) was found to be significant. The other forces were found to be negligible. The domain-averaged lateral force ($\langle F_P\rangle$) is negligible due to the axial symmetry, similar to an isolated spherocylinder \cite{Sanjeevi2020HydrodynamicEffects}. The domain-averaged lift force ($\langle F_L \rangle$) is insignificant because the lift forces on all particles cancel due to the random orientations with respect to each other.
\\

\begin{figure}[!htbp]
    \centering
    \includegraphics[width=1.0\linewidth]{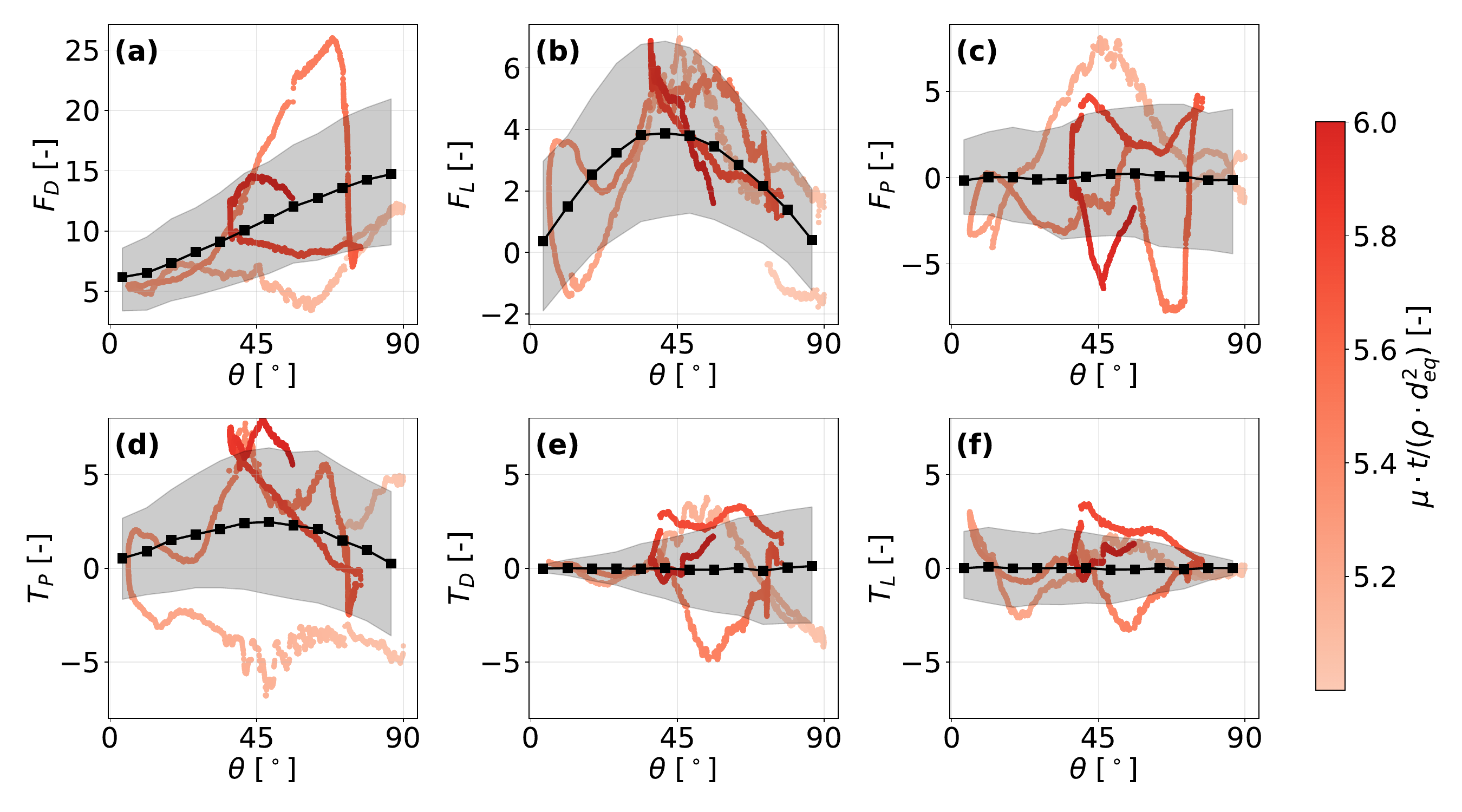}
    \caption{Overview of orientation-dependent quantities at Re$=91.1$, $\phi=0.1$ : (a) Drag force, (b) Lift force, (c) Lateral force, (d) Pitching torque, (e) Torque (drag axis) and (f) Torque (lift axis). The line with markers denotes the mean value, the shaded band indicates the 10th-–90th percentile range, and the colored line accompanied by the colorbar represents an individual particle in the steady state period, with color indicating time. Note, a 0.001 normalized time unit median filter is applied for the particle data for visualization purposes.}
    \label{fig:orientation_dependence}
\end{figure}

Figure \ref{fig:orientation_dependence} illustrates the orientation dependence of the quantities at Re$=91.1$, $\phi=0.1$, where only the drag force ($F_D$), lift force ($F_L$) and pitching torque ($T_P$) are observed to be significant. $F_D$ follows a sine-squared scaling while $F_L$ and $T_P$ show a combined sine and cosine dependence, similar to static spherocylinder assemblies \cite{Sanjeevi2020HydrodynamicEffects}. In addition,  there is significant variability in these quantities due to varying local neighborhood resulting in changes in the  particle-particle interactions and velocity fluctuations. Figure \ref{fig:orientation_dependence} shows that a single particle experiences all different states. A similar variability has also been observed for static multi-particle studies by \citet{Sanjeevi2020HydrodynamicEffects}, \citet{Li2023DirectEllipsoids}, \citet{Huijgen2026AMethod}, and \citet{He2018VariationParticles}. As the fluctuations are nearly symmetric in nature, the fluctuations are quantified using the standard deviation in this study.

\subsection{Drag force}
\begin{figure}
    \centering
    \includegraphics[width=1\linewidth]{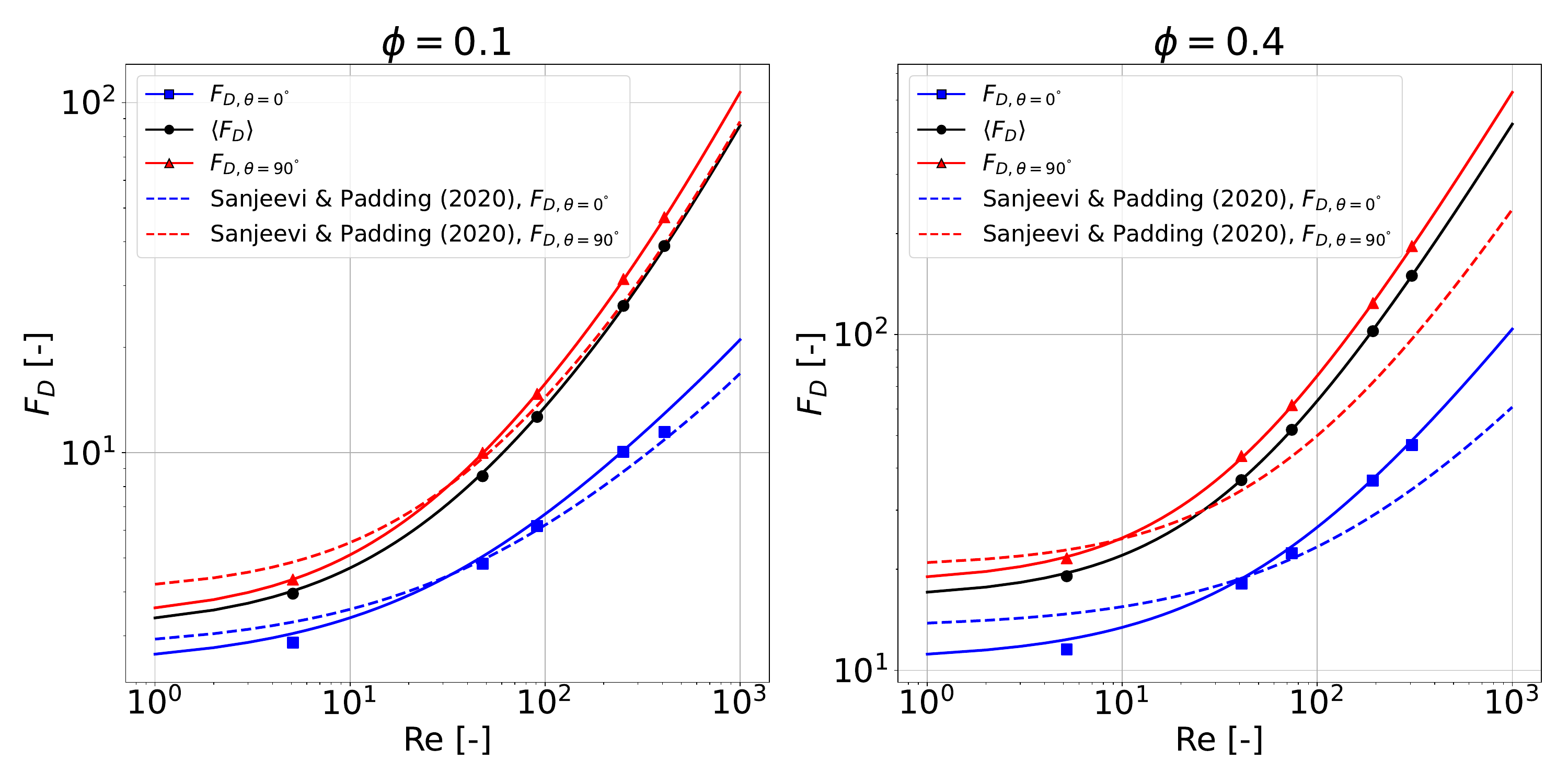}
    \caption{Drag on a dynamic array of spherocylinders along with the fitted correlation compared with static correlation of \citet{Sanjeevi2020HydrodynamicEffects}. Markers denote the data from IBM simulations while solid line denotes the fitted correlation.}
    \label{fig:drag_fit}
\end{figure}

Figure \ref{fig:drag_fit} shows the effect of Re and voidage on the orientation dependent drag force,$F_{D, \theta=0\degree}$ and $F_{D, \theta=90\degree}$, and the average drag force in the domain, $\langle F_D\rangle$. Based on these results, the drag ratio, $F_{D, \theta=90\degree} / F_{D, \theta=0\degree}$, increases with Re, which can be explained by the increase of the from drag force compared to the viscous drag force, which is consistent with isolated and static suspension of spherocylinders \cite{Sanjeevi2018DragNumbers, Sanjeevi2020HydrodynamicEffects, Huijgen2026AMethod}. Note that the average drag force has the same corelation with Re and $\phi$ as the $F_{D, \theta=90^{\degree}}$. It should be noted that the drag force significantly differs from the correlation for static particle assemblies of \citet{Sanjeevi2020HydrodynamicEffects}. However, the general trends are in line with the static correlation and the observations for spheres. 

Consequently, a new drag force correlation is required to describe the dynamic assembly, where the trends with respect to orientation behavior and  drag ratio can be described similar to the correlation of \citet{Sanjeevi2020HydrodynamicEffects}. This results in the following equations.
\begin{gather}
    F_D (\theta)  = F_{D, \theta = 0\degree}  + \left(F_{D, \theta = 90\degree} - F_{D, \theta = 0\degree} \right) \sin^2 \theta \label{eq:fit_drag}\\
    F_{D, \theta = 0\degree, 90\degree} (\mathrm{Re}, \phi) = F_{D, \mathrm{isol}} (1 - \phi)^2 + F_{\phi} + F_{\mathrm{Re}, \phi}
\end{gather}
with:
\begin{gather}
    F_{D, \mathrm{isol}} (\mathrm{Re}) = C_{D, \mathrm{isol}} \frac{\mathrm{Re}}{24}
    \\
    F_{\phi} (\phi) = a \sqrt{\phi} (1 - \phi)^2 + b \frac{\phi}{(1-\phi)^2} \label{eq:Fes}
    \\
    F_{\mathrm{Re,\phi}} (\mathrm{Re}, \phi) = \mathrm{Re}^c \phi^d\left( e (1 - \phi) + \frac{f \phi^3}{1 - \phi} \right) + g \phi (1 - \phi)^2 \mathrm{Re} \label{eq:FRees}
\end{gather}
Note that the drag coefficient for the isolated sphere cylinder, \textit{i.e.,} the drag force in the dilute limit ($\phi\rightarrow0$), is based on the correlation obtained by \citet{Sanjeevi2017OnSpheroids}. The coefficients of the fit are given in Table \ref{tab:drag_lift_coeff}. To determine the domain-averaged drag force, the correlation can be used with the effective average orientation of the particles ($60.41 \degree \pm 1.15 \degree$, which is obtained using the probability density function of the particle orientations). As shown in Figure \ref{fig:drag_fit}, the derived correlation shows good agreement with both the domain-average and orientation-dependent drag forces, yielding relative average errors of 1.3\% and 2.5\%, respectively.

\begin{table}[t]
\centering
\caption{Fitted coefficients for the drag force and lift force magnitude correlation for a dynamic array of spherocylinders, using the functional form from Equations \ref{eq:Fes} and \ref{eq:FRees}.}
\label{tab:drag_lift_coeff}

\begin{tabular}{ccccccc}
\toprule
Coefficient & $F_{D, \theta=0\degree}$ & $F_{D, \theta=90\degree}$ & $\sigma_{F_D, \theta = 0\degree}$ & $\sigma_{F_D, \theta = 90\degree}$ & $F_{L, \text{mag}}$ & $\sigma_{F_L, \phi} + \sigma_{F_L, Re, \phi}$ \\
\midrule
$a$ & 2.075  & 1.283    &   2.205   &   1.413  & 1.017  & 0.770 \\
$b$ & 8.877  & 15.721   &   2.537   &   6.01   & 7.144  & 2.390 \\
$c$ & 0.795  & 0.944    &   1.015   &   1.023  & 1.038  & 0.848 \\
$d$ & 1.236  & 2.223    &   0.837   &   0.854  & 1.013  & 1.354 \\
$e$ & 1.424  & 3.356    &   -0.538  &   -1.176 & 1.405  & -0.103\\
$f$ & 4.105  & 22.873   &   1.807   &   5.364  & 4.532  & 4.463 \\
$g$ & -0.074 & 0.685    &   1.105   &   2.544  & -1.449 & 0.149 \\
\bottomrule
\end{tabular}
\end{table}
As discussed in \ref{sec:forces_torques}, the varying local neighborhood of the freely moving particles introduces significant variability in the orientation-dependent drag force, which can be described by a correlation for the standard deviation. As shown in Figure \ref{fig:orientation_dependence}(a), the standard deviation shows a similar sine-squared dependence with respect to the orientation angle as the mean, similar to the observations for static spherocylinder assemblies and ellipsoids \cite{He2018VariationParticles, Huijgen2026AMethod, Sanjeevi2020HydrodynamicEffects}. The trend originates from the form drag \citet{He2018VariationParticles} and is attributed to the increased projected area with $\theta$ for the form drag and thereby to an increased sensitivity to the local neighborhood. Therefore, the correlation for the standard deviation has a similar shape as the mean and is given in Equations \ref{eq:fit_sd} and \ref{eq:drag_sd_90}. Here, $\sigma_{F_D, \phi}$ and $\sigma_{F_D, \mathrm{Re}, \phi}$ follow the same functional form as Equations \ref{eq:Fes} and \ref{eq:FRees}, respectively. Using the coefficients in Table \ref{tab:drag_lift_coeff}], the correlation has a relative deviation of 4\%.

\begin{gather}
    \sigma_{F_D} (\theta)  = \sigma_{F_D, \theta = 0\degree}  + \left(\sigma_{F_D, \theta = 90\degree} - \sigma_{F_D, \theta = 0\degree} \right) \sin^2 \theta \label{eq:fit_sd} \\
    \sigma_{F_D, \theta = 0\degree, 90\degree} (\mathrm{Re}, \phi) = \sigma_{F_D, \phi} + \sigma_{F_D, \mathrm{Re}, \phi} \label{eq:drag_sd_90}
\end{gather}

\subsection{Lift force}
\begin{figure}
    \centering
    \includegraphics[width=1\linewidth]{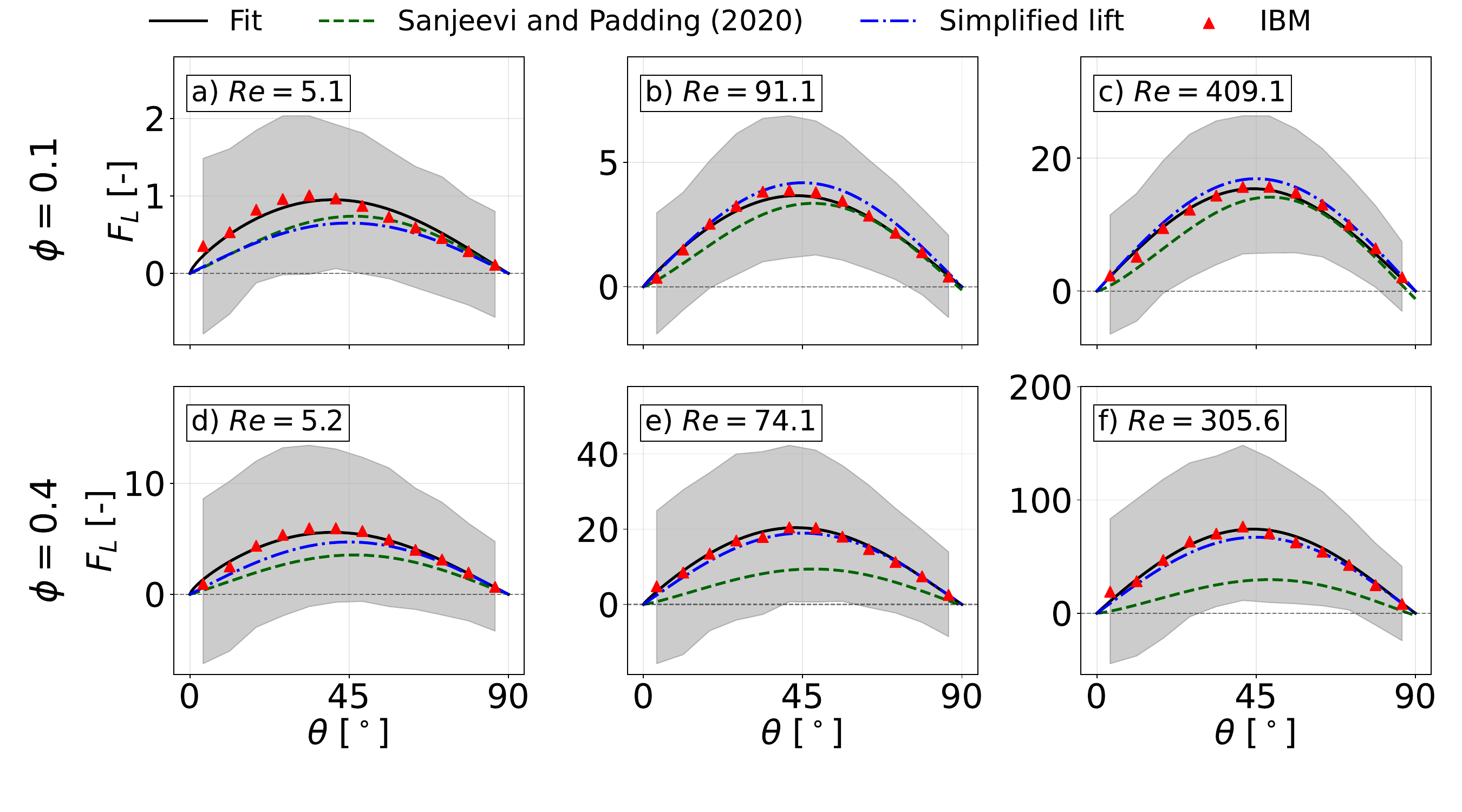}
    \caption{A comparison of the orientation-dependent lift force for a dynamic array of spherocylinders at various conditions. Symbols represents the mean values from the dynamic IBM simulations, the solid line represents the fit from Equation \ref{eq:fit_lift}, and the dashed line denotes the static spherocylinders fit of \citet{Sanjeevi2020HydrodynamicEffects}. The grey band denotes the $10^\mathrm{th}-90^\mathrm{th}$ percentile range.}
    \label{fig:Lift_orientation_dependence}
\end{figure}

Similar to static spherocylinder assemblies \cite{Huijgen2026AMethod, Sanjeevi2020HydrodynamicEffects}, the orientation dependent lift force for dynamic spherocylinder increases with solid fraction and Reynolds number as shown in Figure \ref{fig:Lift_orientation_dependence}. However, the variability in the lift force was observed to be much larger compared to static assemblies, which can be explained by the broader number of configurations particles experience and the rotation of the particles causing the Magnus effect \cite{Bagchi2002EffectRe}. This even led to negative lift forces as shown in Figure \ref{fig:Lift_orientation_dependence}. Like the drag force, the difference between the static results and the current work becomes pronounced as $\phi$ increases. In contrast to static spherocylinders assemblies \cite{Huijgen2026AMethod}, the lift force shows a small right skew at lower Re, which diminishes when increasing Re. The difference in the behavior of the lift force can be attributed to the mobility of the particles, a lower number of independent configuration compared to dynamic assemblies, and a difference in boundary conditions.
\\

To capture the lift force for dynamic spherocylinders, a new correlation is derived on basis of the correlation developed by \citet{Sanjeevi2020HydrodynamicEffects}. The result is shown in Equations \ref{eq:fit_lift}--\ref{eq:lift_angle_exponents}, where the isolated magnitude contribution is the isolated spherocylinder correlation of \citet{Sanjeevi2018DragNumbers} and $S_{f,\theta}$ is the skewness. The other two contributions, $ F_{L_\phi}$ and $F_{L_{\mathrm{Re}, \phi}}$ have the same functional form as Equation \ref{eq:Fes} and Equation \ref{eq:FRees}, respectively. The coefficients for the correlations are given in Table \ref{tab:drag_lift_coeff} and Table \ref{tab:angle_lift_coeff}. The derived correlation has a mean deviation of 7.7\%. 
\begin{gather}
    F_{L, \theta} = F_{L, \mathrm{mag}} (\mathrm{Re} , \phi) S_{f. \theta} (\mathrm{Re} , \theta) \label{eq:fit_lift} \\
    F_{L, \mathrm{mag}} (\mathrm{Re}, \phi) = F_{L, \mathrm{isol}} (1 - \phi)^2 + F_{L_\phi} + F_{L_{\mathrm{Re}, \phi}} \label{eq:lift_force_mag} \\
    S_{f. \theta} (\mathrm{Re} , \theta) = \sin^{1 +n}(\theta) \cos^{1 +m}(\theta) \\
    n = \frac{\beta_1}{1 + \beta_2\mathrm{Re}/\beta_3} \quad m = \frac{\beta_4}{1 + \beta_5\mathrm{Re}/\beta_3} \label{eq:lift_angle_exponents}
\end{gather}
Additionally, the obtained lift force was compared to the simplified lift expression proposed by \citet{Sanjeevi2020HydrodynamicEffects}, which is given by Equation \ref{eq::results::simplifiedliftmodel}. 
\begin{equation}\label{eq::results::simplifiedliftmodel}
     F_{L, \theta} =  ( F_{D, \theta=90^{\degree}} -   F_{D, \theta=0^{\degree}}) \sin
     (\theta) \cos (\theta)
\end{equation}
This simplified expression exhibits a mean deviation of 14.3\% to the simulation, which improves to 9.2\%  when considering Re $> 100$ because the skew diminishes. Although the correlation of \citet{Sanjeevi2020HydrodynamicEffects} is elegant and relatively cheap method, Equations \ref{eq:fit_lift}--\ref{eq:lift_angle_exponents} provide a more accurate description of the lift force.  

\begin{table}[t]
\centering
\caption{Fitted coefficients for the angular dependence correlation for the mean (Equation \ref{eq:lift_angle_exponents}) and standard deviation (Equation \ref{eq:fit_sd_lift_angle}) of the orientation-dependent lift force.}
\label{tab:angle_lift_coeff}

\begin{tabular}{ccccc}
\cline{1-2} \cline{4-5}
Coefficient & $S_{f. \theta}$ & &Coefficient & $S_{\sigma_{F_L}}$ \\
\cline{1-2} \cline{4-5}
$\beta_1$ & -0.287 & & $\gamma_1$ & 4.614  \\
$\beta_2$ & 4.807 & & $\gamma_2$ & 2.289 \\
$\beta_3$ & 192.191 & & $\gamma_3$ & 12.606 \\
$\beta_4$ & 0.0306 & & $\gamma_4$ &  -0.76\\
$\beta_5$ & -0.0582 & & $\gamma_5$ & 0.116 \\ \cline{1-2}
          & & & $\gamma_6$ & 0.816 \\
          & & & $\gamma_7$ & 1.39\\
\cline{4-5}
\end{tabular}
\end{table}

\begin{figure}
    \centering
    \includegraphics[width=1\linewidth]{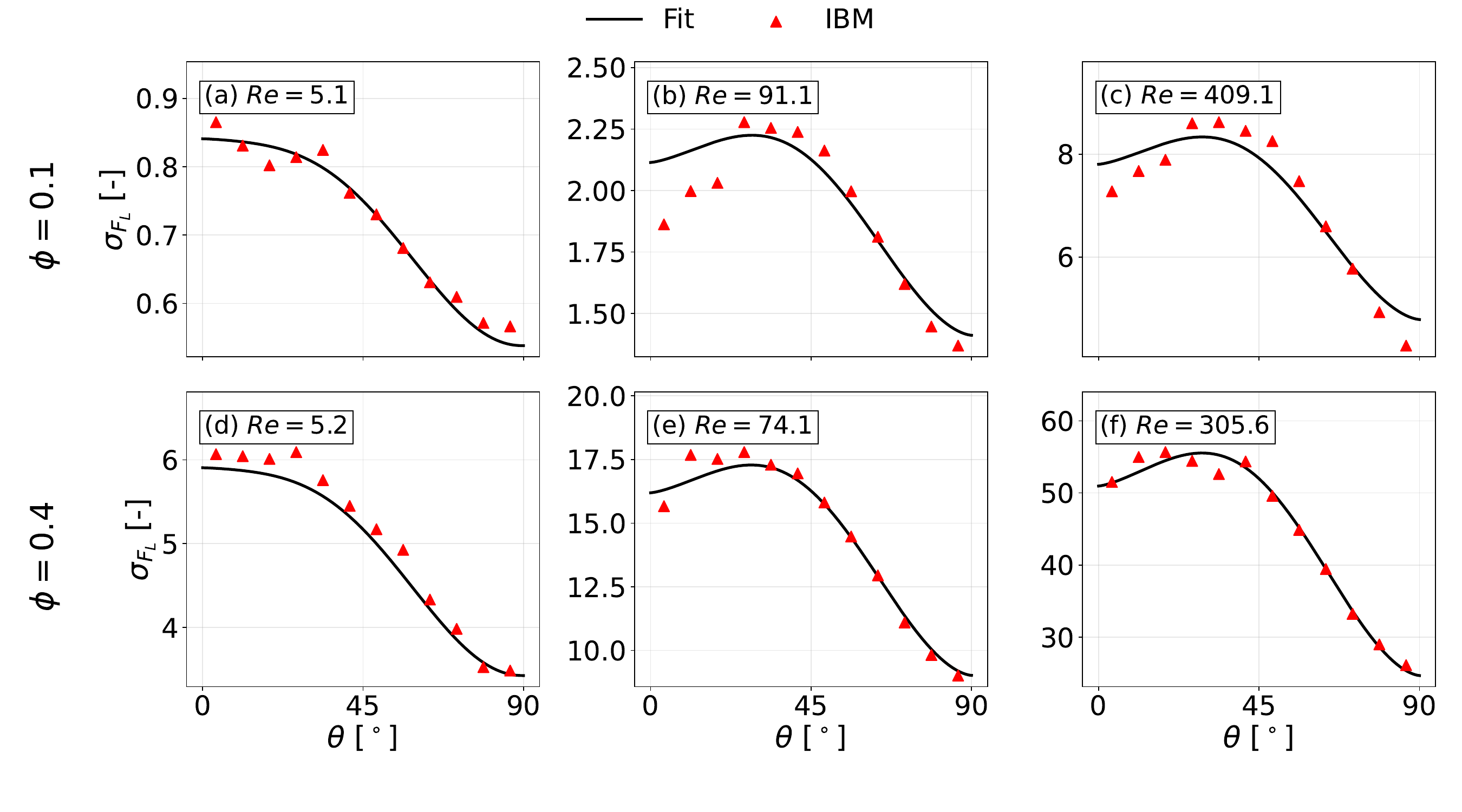}
    \caption{Standard deviation of the orientation-dependent lift force for a dynamic array of spherocylinders at various conditions. Symbols represents the dynamic IBM simulations and the solid line represents the fit from Equation \ref{eq:fit_sd_lift}.}
    \label{fig:Lift_SD}
\end{figure}

Subsequently, Figure \ref{fig:Lift_SD} shows that the standard deviation of the lift is nearly monotonic decreasing with $\theta$ at low Re, which can be attributed to the reduction of the projected area of the dominant viscous forces with increasing $\theta$ and thereby a decrease in the sensitivity of the lift force on the local configuration. While  at higher Re, the standard deviation first increases slightly before by a sharp decrease after $\theta \approx 30^{\degree}$. This non-monotomic behavior can be explained by the dominance of the pressure forces. These pressure forces increase with $\theta$, but their contribution to the lift force decreases beyond $\theta \approx 45^{\degree}$. To describe this behavior, a correlation for the standard deviation is derived in Equations \ref{eq:fit_sd_lift}--\ref{eq:fit_sd_lift_angle}. The contributing terms, $\sigma_{F_L, \phi}$ and $\sigma_{F_L, \mathrm{Re}, \phi}$ have the same functional form as Equations \ref{eq:Fes} and \ref{eq:FRees}, respectively. Using the coefficients listed in Table \ref{tab:drag_lift_coeff} and Table \ref{tab:angle_lift_coeff}, the resulting correlation has a mean deviation of 3.6\%.
\begin{gather}
    \sigma_{F_L} (\theta)  = \sigma_{F_L, \phi} + \sigma_{F_L, \mathrm{Re}, \phi}  + \left(F_{L, \mathrm{mag}} - F_{L, \mathrm{isol}} (1 - \phi)^2 \right) S_{\sigma_{F_L}} (\mathrm{Re}, \theta) \label{eq:fit_sd_lift} \\
    S_{\sigma_{F_L}} (\mathrm{Re}, \theta)  = \frac{\gamma_1 + \gamma_2 \mathrm{Re}}{1 + \gamma_3 \mathrm{Re}}   (1 - \sin^4\theta) + \frac{\gamma_4 + \gamma_5 \mathrm{Re}}{1 + \gamma_6 \mathrm{Re}} \sin ^{\gamma_7} \theta \cos ^{\gamma_7} \theta \label{eq:fit_sd_lift_angle}
\end{gather}

\subsection{Pitching torque}
\begin{figure}
    \centering
    \includegraphics[width=1\linewidth]{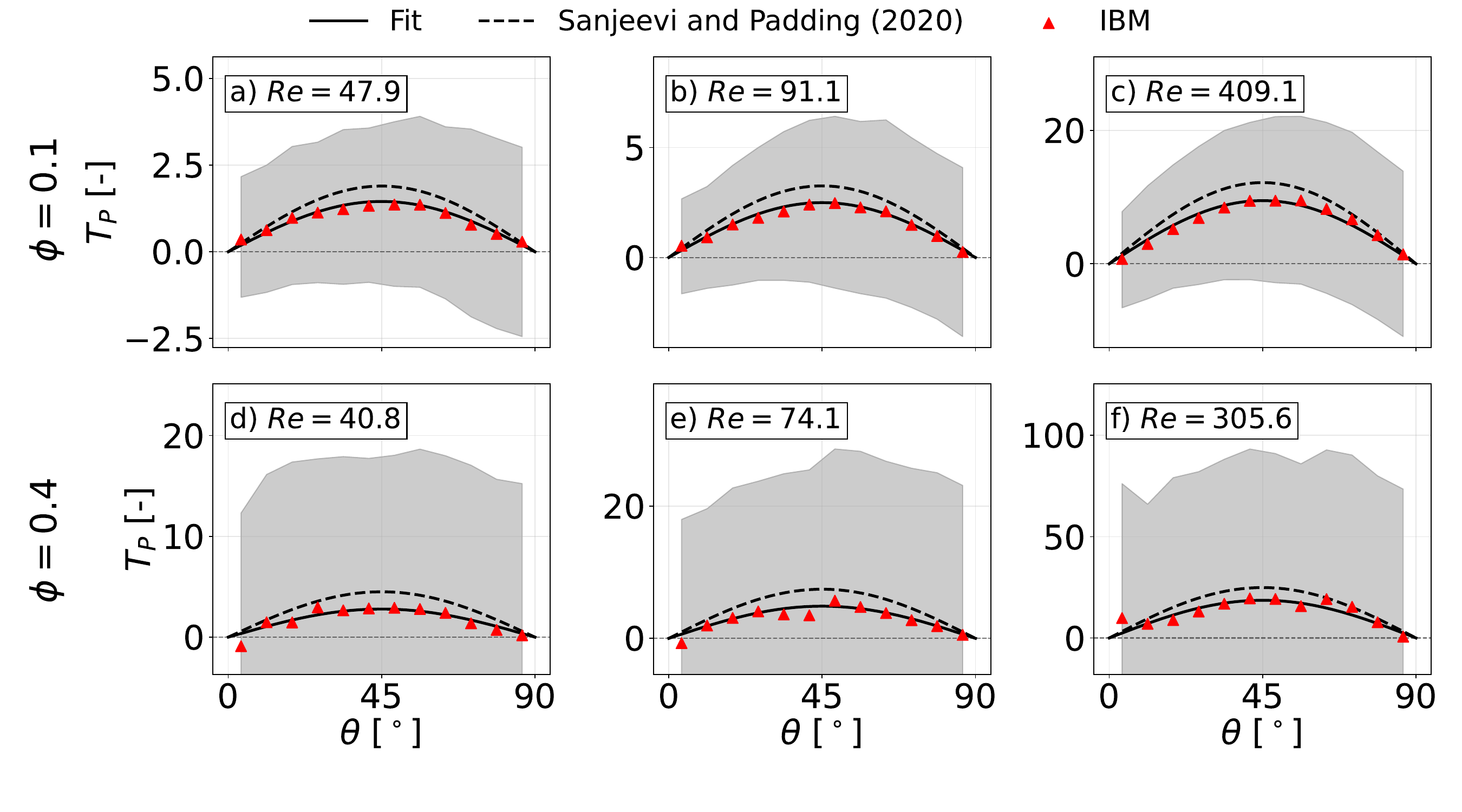}
    \caption{A comparison of the orientation-dependent pitching torque for a dynamic array of spherocylinders at various conditions. Symbols represents the mean values from the dynamic IBM simulations, the solid line represents the fit from \ref{eq:mean_pitch_fit}, and the dashed line denotes the static spherocylinders fit of \citet{Sanjeevi2020HydrodynamicEffects}. The grey band denotes the $10^\mathrm{th}-90^\mathrm{th}$ percentile range. For visualization purposes, the axis is truncated at $\phi=0.4$.}
    \label{fig:Pitch_orientation_dependence}
\end{figure}

Finally, the pitching is considered in figure \ref{fig:Pitch_orientation_dependence}. Comparing the different Re, the pitching torque diminishes at lower Re, which has also been observed for static assemblies \cite{Sanjeevi2020HydrodynamicEffects}. Therefore, the correlation for pitching torque is only developed for $40 \leq Re \leq 500$. While the magnitude is slightly lower compared to static assemblies \cite{Sanjeevi2020HydrodynamicEffects}, the shape is similar. Therefore, the correlation given in Equations \ref{eq:mean_pitch_fit}--\ref{eq:pitch_mag_expression} is refitted using the isolated correlation of \citet{Sanjeevi2018DragNumbers} for  $T_{P, \mathrm{isol}}$. Using the adjusted coefficients in Table \ref{tab:fit_pitch}, the correlation has a 12.1\% mean deviation relative to the pitching torque averaged over all bins. 
\begin{gather}
    T_{P, \theta} = T_{P, \mathrm{mag}} (\mathrm{Re} , \phi) \sin\theta \cos \theta \label{eq:mean_pitch_fit}  \\
    T_{P, \mathrm{mag}} (\mathrm{Re}, \phi) = T_{P, \mathrm{isol}} (1 - \phi)^2 + T_{P, \mathrm{Re}, \phi}  \label{eq:pitch_mag}\\
    T_{P, \mathrm{Re,\phi}} (\mathrm{Re}, \phi) = \mathrm{Re}^a \phi^b\left( c (1 - \phi) + \frac{d \phi^3}{1 - \phi} \right) + e \phi (1 - \phi)^2 \mathrm{Re} \label{eq:pitch_mag_expression}
\end{gather}
\begin{table}[t]
\centering
\caption{Fitted coefficients for the mean and standard deviation of the orientation-dependent pitching torque, from Equations \ref{eq:mean_pitch_fit}--\ref{eq:pitch_mag_expression}}
\label{tab:fit_pitch}

\begin{tabular}{cccccc}
\cline{1-3} \cline{5-6}

Coefficient & $T_{P, \mathrm{Re,\phi}}$ & $\sigma_{T_P, \mathrm{Re}, \phi}$ & &Coefficient & $S_{\sigma_{T_P}, \theta}$ \\
\cline{1-3} \cline{5-6}

$a$ & 0.953 & -0.831 & & $c_1$ & -0.001   \\
$b$ & 2.242 & 0.386 & &$c_2$ & 1.129 \\
$c$ & 0.768 & 33.955 & &$c_3$ & 2.231 \\
$d$ & 3.694 & 774.447 & &$c_4$ & 3.557 \\
$e$ & 0.17 & -1.320 & &$c_5$ & 2.041 \\ \cline{1-3}
          & &  & &$c_6$ & 9.012 \\
          & &  & &$c_7$ & 2.035\\ \cline{5-6}

\end{tabular}
\end{table}
\\

As shown in Figure \ref{fig:Pitch_orientation_dependence}, the pitching torque exhibits significant variability, where sometimes negative instantaneous of pitching torque are observed. At denser packing, the variability becomes more pronounced as seen in Figure \ref{fig:Pitch_orientation_dependence} (d)--(f), which can be explained by the crowding resulting in significant non-uniformity in the flow field and thus yielding a noisier trend of the mean torque \cite{CHERON2024104692}. These high values of  variability are also reported for static assemblies of ellipsoids and spherocylinders \cite{Sanjeevi2020HydrodynamicEffects,He2018VariationParticles}. However, the magnitude and the frequency of the negative pitching torques is increased in the freely moving assemblies, which can be attributed to the dynamics, free rotation and collisions of the particles. Specifically for particle collision, immediate reversal of the pitching torque direction has also been observed, as shown in Figure \ref{fig:orientation_dependence}(d). 
\\

To provide a measure for the variability of the pitching torque, a correlation for the standard deviation of the pitching torque is derived based on Equation \ref{eq:fit_sd_pitch} and Equation \ref{eq:fit_sd_pitch_angle}. 
\begin{gather}
    \sigma_{T_P} (\theta)  = \sigma_{T_P, \mathrm{Re}, \phi}  + \left(T_{P, \mathrm{mag}} - T_{P, \mathrm{isol}} (1 - \phi)^2 \right) S_{\sigma_{T_P}, \theta} (\mathrm{Re}, \phi, \theta) \label{eq:fit_sd_pitch} \\
    S_{\sigma_{T_P}, \theta} (\mathrm{Re}, \phi, \theta)  = (c_1 \mathrm{Re}  + c_2) (1-\phi)^{c_3} \left(1 - \exp (-c_4 \sin^{c_5} \theta)\right) + c_6 (1-\phi)^{c_7} \label{eq:fit_sd_pitch_angle}
\end{gather}
Here, $\sigma_{T_P, \mathrm{Re}, \phi}$ has the same functional form as the mean pitching torque given by Equation \ref{eq:pitch_mag_expression}. Using the coefficients in Table \ref{tab:fit_pitch}, the resulting correlation has a mean deviation of 2.8\% relative to the simulation. The correlation show that the standard deviation of the pitching torque increases with $\theta$ up to $\theta \approx 45\degree$, after which it remains constant, which can be explained by  the interplay of the pressure forces and the effective lever arm. As $\theta$ increases, the projected area of the pressure forces increases, while the effective lever arm shifts towards the geometric center of the particle \cite{Castang2021PressureRange, Sanjeevi2017OnSpheroids}. As a consequence, the sensitivity of the pitching torque initially increases to $\theta\approx45\degree$ then plateaus, explaining the observed trend for the standard deviation.

\subsection{Neighbor-induced fluctuations}
As shown earlier, the quantities exhibit fluctuations due to the presence of neighboring particles and the mobility of the particles. To incorporate these fluctuations into an Euler-Lagrange framework, two classes of methods exist in literature: (i) deterministic approach and (ii) stochastic approach. The deterministic approach maps the fluctuations to the local conditions, which requires a detailed analysis of the local neighborhood \cite{Lattanzi2022StochasticFlows, Akiki2017PairwiseSpheres, Seyed-Ahmadi2020Microstructure-informedFlows}. This information is rarely available in CFD-DEM simulations and it is expensive to obtain. Moreover, the orientation of the spherocylinders in the local neighborhood further complicates the development of a deterministic model. In contrast, the stochastic approach models these fluctuations based on higher-order statistics without requiring information about the local neighborhood \cite{Lattanzi2022StochasticFlows}. Consequently, the stochastic approach, such as the Langevin model given by \citet{Lattanzi2022StochasticFlows}, will be used in this work. 
\\

\begin{figure}
    \centering
    \begin{subfigure}[t]{1\textwidth}
        \centering
        \includegraphics[width=0.8\textwidth, trim={0 0 0 55}, clip]{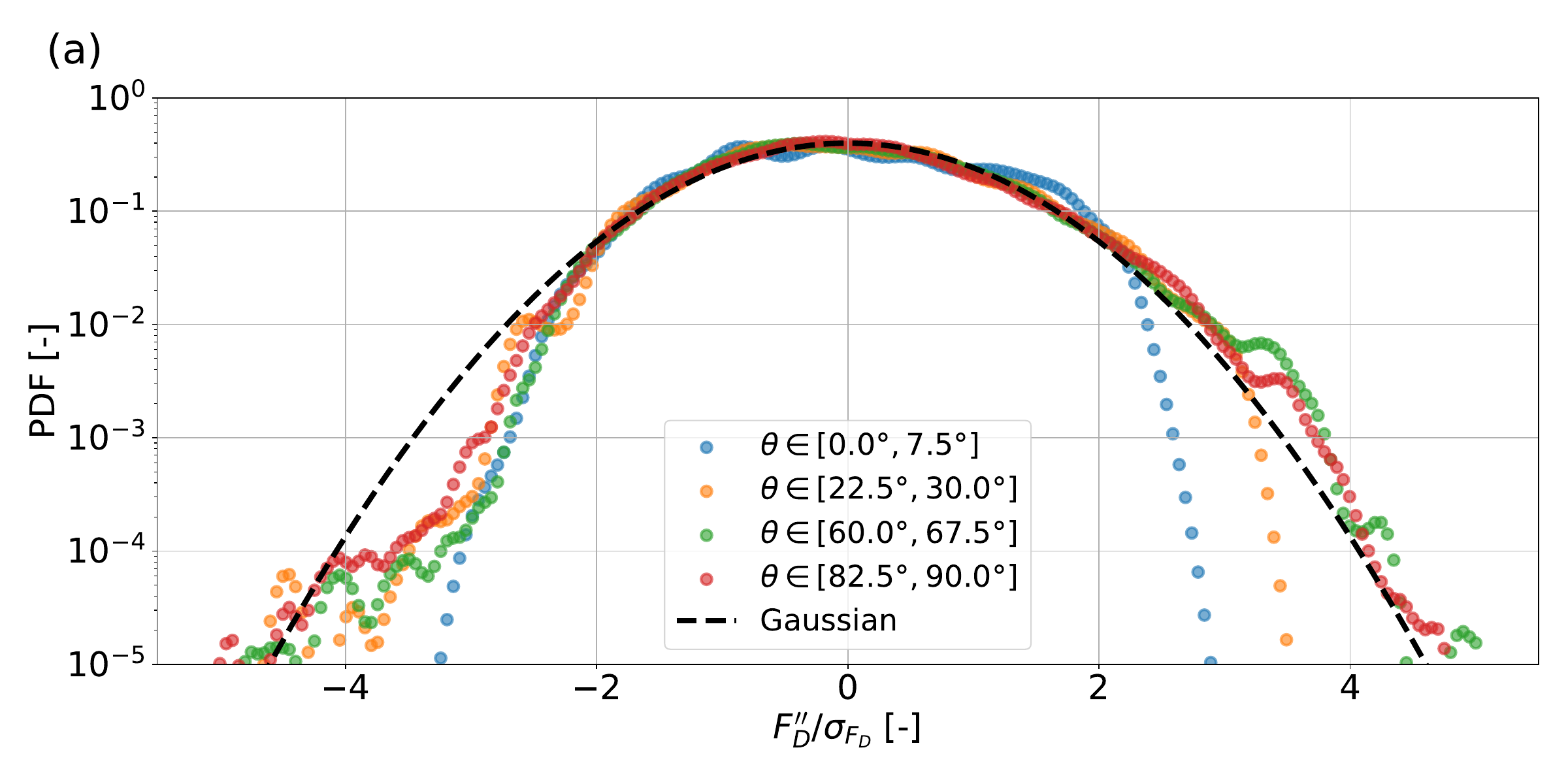}
        \subcaption{Probability density function of the orientation-dependent drag force fluctuation at $\mathrm{Re}=80.9, \phi=0.3$.}\label{fig:fluctuation_analysis:a}
    \end{subfigure}
    \begin{subfigure}[t]{0.49\textwidth}
        \centering
        \includegraphics[width=\textwidth, trim={0 0 0 55}, clip]{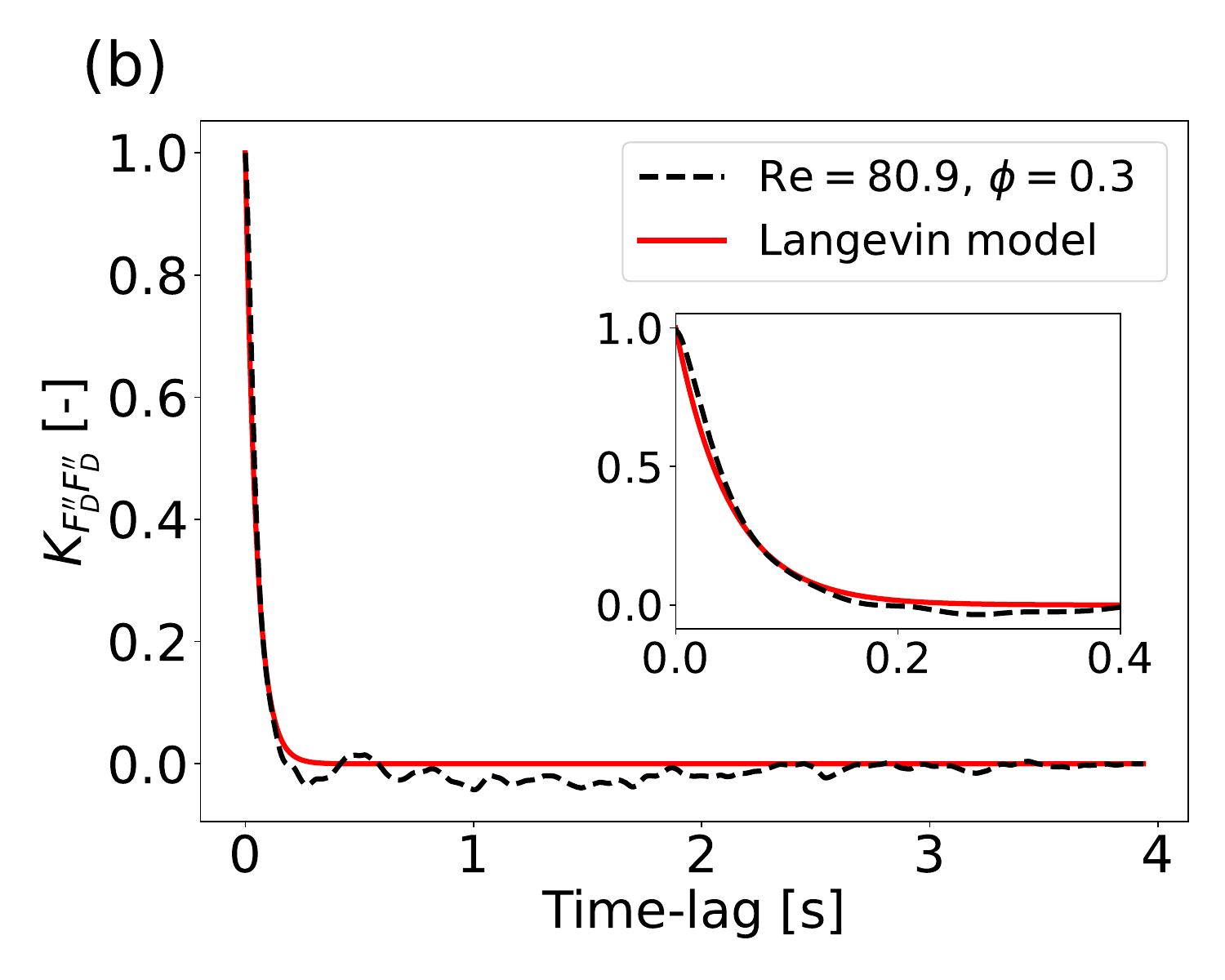}
        \subcaption{Comparison of the auto-covariance of the drag force fluctuations with the theoretical Langevin model $\left(\exp(\frac{-s}{\tau_F})\right)$ at $\mathrm{Re}=80.9, \phi=0.3$.}\label{fig:langevin_model}
    \end{subfigure}
    \hfill 
    \begin{subfigure}[t]{0.49\textwidth}
        \centering
        \includegraphics[width=\textwidth, trim={0 0 0 55}, clip]{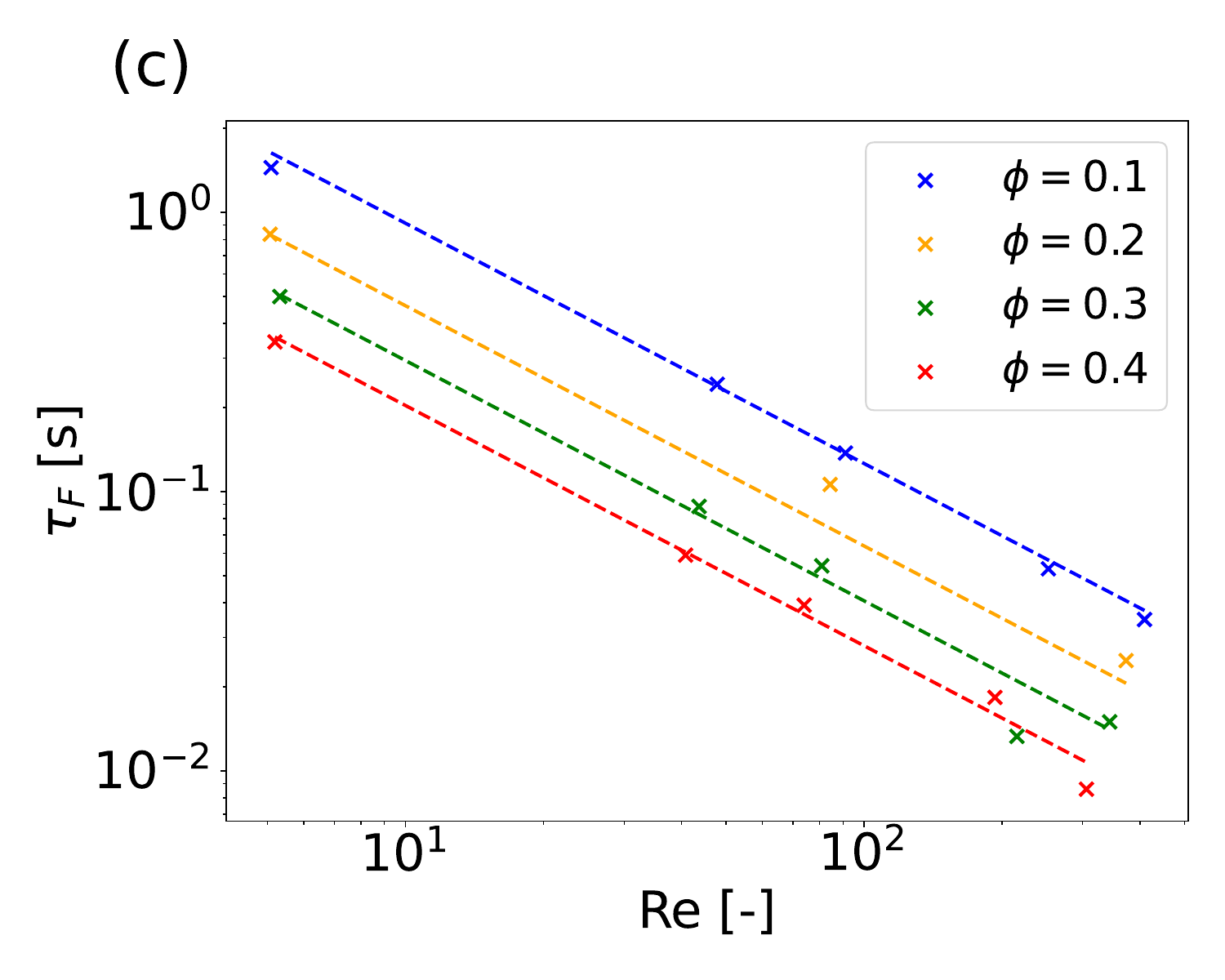}
        \subcaption{ Integral timescale at different Re and $\phi$ along with fit.}\label{fig::timescales}
    \end{subfigure}
    \caption{Deriving integral time scale from the auto-covariance of the drag force fluctuations}
    \label{fig:fluctuation_analysis}
\end{figure}

First, the Langevin model of \citet{Lattanzi2022StochasticFlows} will be briefly described. For details on this numerical treatment in Euler-Lagrange simulations, the reader is referred to the work of \citet{Lattanzi2022StochasticFlows}.  The model is given by Equations \ref{eq:decomposition}--\ref{eq:OU_process}. In this model, the quantity is decomposed into the mean component ($\overline{F}$) and the fluctuating component ($F''$). In a Euler-Lagrange simulation, $\overline{F}$ is obtained by the derived mean closures, while $F''$ is initialized from a Gaussian distribution using the derived standard deviation ($\sigma_F$) closures. Subsequently, the fluctuations are updated in time by an Ornstein-Uhlenbeck process with an integral timescale ($\tau_F$) that represents how long a given fluctuation persists before decaying. The resulting equation is a mean-reverting process that requires careful numerical treatment due to the Wiener process increment ($d W_t = Z\sqrt{dt}$ with $Z \sim \mathcal{N}(0, 1)$). 

\begin{align}
    &F = \overline{F} + F'' \label{eq:decomposition} \\
    &d F'' = -\frac{1}{\tau_F} F'' dt + \sqrt{\frac{2}{\tau_F}}\sigma_F dW_t \label{eq:OU_process}
\end{align}
Consequently, to apply this model, the fluctuation of the quantity ($F''$) must follow a Gaussian distribution \cite{Lattanzi2022StochasticFlows}, which is confirmed by Figure \ref{fig:fluctuation_analysis:a}. Small deviations from the perfect Gaussian distribution are observed at the ends of the distribution, which has a minimal impact due to the very low probability. Similar findings were observed for the other quantities throughout the parameter space. Therefore, the Langevin model is applicable for all the hydrodynamic quantities in this study.
\\

To obtain the integral time scale ($\tau_F$), the particle-averaged auto-covariance is computed for the orientation-dependent drag force fluctuation in Equations \ref{eq:auto-covariance} and \ref{eq:auto-covariance2}. Here, $F_{D,i}$ is the drag force acting on particle $i$ and $F_D(\theta_i(t))$ is the mean drag force corresponding to the instantaneous orientations of particle $i$ given by Equation \ref{eq:fit_drag}. Subsequently, $\tau_F$ is obtained by integrating the auto-covariance with respect to the time-lag ($s$) as shown in Equation \ref{eq:tauf_determination} \cite{Lattanzi2020StochasticFlows}. Since the local neighborhood causes fluctuations for all quantities, this time scale also governs the lift force and pitching torque.

\begin{gather}
    K_{F_D'' F_D''} (s) = \frac{\langle F_{D,i}'' (t+s) F_{D,i}(t)''\rangle}{\langle F_{D,i}''(t)F_{D,i}''(t)\rangle} \label{eq:auto-covariance} \\
     F_{D,i}''(t) = F_{D,i} - F_D(\theta_i(t)) \label{eq:auto-covariance2} \\
     \tau_F = \int_0 ^{\infty}  K_{F_D'' F_D''} (s) ds \label{eq:tauf_determination}
\end{gather}

As shown in Figure \ref{fig:langevin_model}, the auto-covariance decay from the simulation shows good agreement with the theoretical Langevin process decay using the determined $\tau_F$ at $\mathrm{Re}=80.9, \phi=0.3$. Similarly, $\tau_F$ is computed for the entire parameter space as shown in Figure \ref{fig::timescales}. Increasing both the Reynolds number and solid fraction results in a smaller time scale, which can be explained by faster evolving dynamics and a higher frequency of collisions redirecting particle momentum, respectively \cite{Lattanzi2022StochasticFlows}. To model these effects, a correlation for $\tau_F$, in seconds, is derived in Equation \ref{eq:timescale}, where $a = 1.0495$ [s], $b = 0.860$ and $c = 0.839$. The fit has a mean relative deviation of 11.8\%.

\begin{gather}
    \tau_F (\mathrm{Re}, \phi) = a \, \mathrm{Re}^{-b} \left(\frac{1-\phi}{\phi}\right)^c \quad [s] \label{eq:timescale}
\end{gather}

\section{Conclusion}
The drag force, lift force and torque on dynamic assemblies of aspect ratio 4 spherocylinders have been numerically investigated using a second-order ghost-cell Immersed Boundary method with a bisection algorithm to handle particle collisions. Extensive validation has been performed to validate the fluid-solid coupling and periodic boundary conditions.
\\

The simulations revealed that the spherocylinders have a mild preference to align perpendicular to the flow direction, while attaining a random mutual orientation relative to each other. Furthermore, the resulting orientation was independent of the initial configuration. When analyzing all forces averaged over the domain, only the domain-averaged drag force was found to be significant. In contrast, the orientation-dependent analysis revealed that drag force, lift force, and pitching torque are significant for individual particles. Moreover, the orientation-dependent quantities exhibited significant variability due to the varying local neighborhood of the particles.
\\

To correct for the mobility of the particles, a new drag correlation is developed by refitting the coefficients of the static correlation of \citet{Sanjeevi2020HydrodynamicEffects}. The obtained correlation has a squared sinusoidal trend for orientation-dependent drag force, and the domain-averaged drag force for an Euler-Euler simulation can be determined by using the effective orientation angle (which is $60.41 \degree \pm 1.15 \degree$). The fit has a relative error of 2.5\% and 1.3\% for the orientation-dependent and domain-averaged drag forces, respectively. To account for the variability, the standard deviation was also fitted with a mean relative error of 4\%.
\\

The orientation-dependent lift force exhibited a right skew in the trend with $\theta$, which decreases as Re increases. In addition, the lift force was found to be larger than a static assembly \cite{Sanjeevi2020HydrodynamicEffects}, which can be attributed to the collisions and the mobility of particles causing the Magnus effect \cite{Bagchi2002EffectRe}. A closure was developed for both the mean and standard deviation, yielding mean relative errors of 7.7\% and 3.6\%, respectively. 
\\

Similar to the static assembly of \citet{Sanjeevi2020HydrodynamicEffects}, the pitching torque was observed to be symmetric with $\theta$. However, large variability and slightly smaller pitching torques were obtained compared to the static assembly, which can be attributed to the dynamics of the particles, collisions, and non-uniform local flow conditions. These effects become more pronounced in denser assemblies, resulting in noisier trends with $\theta$. To describe the torque, a closure was fitted for both the mean and the standard deviation, yielding mean relative errors of 12.1\% and 2.8\%, respectively.
\\

To account for the neighbor-induced variability in Euler-Lagrange simulations, the stochastic model of \citet{Lattanzi2022StochasticFlows} was adapted. The applicability of this model for dynamic assemblies of spherocylinders was verified. Subsequently, a closure for the integral time scale was developed with a mean relative error of 11.8\%. The combination of the closure of the integral timescale and standard deviation can be used to model the local variability of forces and torques in CFD-DEM simulations.
\\

These proposed correlations provide a more realistic description of non-spherical particles in fluidized beds accounting for the dynamics and the local fluctuations of the forces and torques. Consequently, they can be used as inputs for both Euler-Euler and Euler-Lagrange simulations. To improve on the current work, deterministic models of the fluctuations and the effect of the aspect ratio of the spherocylinders on the obtained results should be investigated.

\section{AI statement}
AI tools (GPT-5, GPT-5.2, and GPT-5.4) were used to assist with implementing the collision algorithm, generating post-processing code, and for spelling and grammar checks during manuscript preparation. AI was not used for data analysis, interpretation of results, or scientific writing. The authors reviewed and verified all outputs and take full responsibility for the content of the manuscript.

\section*{Acknowledgment}
This publication is part of the project Understanding of wet agglomeration of non-spherical particles in fluidized beds with project number 19951 of the Open Technology Programme, which is financed by the Dutch Research Council (NWO). This work used the Dutch national e-infrastructure with the support of the SURF Cooperative using grant no. EINF-15093 and EINF-19266.

\section{Data availability}
The data underlying this publication and the associated data manipulation scripts are published in \url{https://doi.org/10.4121/9ccd5cfd-2cb0-4f6a-a494-6a6318ebcca3}. 


\bibliographystyle{plainnat}
\bibliography{references_offline}

\end{document}